\documentclass[12pt]{article}

\usepackage[a4paper,margin=1in]{geometry}
\usepackage{amsmath,amssymb}
\usepackage[numbers]{natbib}

\usepackage{pdflscape}
\usepackage{float}
\usepackage{amsmath, amssymb, amsthm}
\usepackage{comment}
\usepackage{booktabs}
\usepackage{array}
\usepackage{multirow}
\usepackage{makecell}
\usepackage{adjustbox}
\usepackage{placeins}
\usepackage{float}

\usepackage{caption}
\usepackage{hyperref}
\usepackage{booktabs}
\usepackage{float}

\usepackage{booktabs}
\usepackage{graphicx}
\usepackage[table]{xcolor}
\usepackage{multirow}
\usepackage{authblk}

\newcommand{\myfig}[4]{%
\begin{figure}[!htbp]
\centering
\includegraphics[width=#1]{#2}
\caption{#3}
\label{#4}
\end{figure}
}

\title{Degree-Corrected Motif Closure for Graph Contrastive Recommendation}

\author[1,6]{Muhammad Naeem}
\author[1]{Jian Yu}
\author[2]{Zardad Khan}
\author[3]{Pola Wang}
\author[4]{Zhizhong Liu}
\author[5]{Guiling Wang}

\affil[1]{School of Engineering, Computer and Mathematical Sciences, Auckland University of Technology, Auckland, New Zealand.}

\affil[2]{Department of Statistics and Business Analytics, United Arab Emirates University, Al Ain, United Arab Emirates.}

\affil[3]{School of Hospitality and Tourism, Auckland University of Technology, Auckland, New Zealand.}

\affil[4]{School of Computer and Control Engineering, Yantai University, Yantai 264005, China.}

\affil[5]{School of Artificial Intelligence and Computer Science, North China University of Technology, Beijing 100144, China.}

\affil[6]{Department of Statistics, Abdul Wali Khan University, Mardan, 23200, Pakistan}
\affil[*]{Corresponding author: Muhammad Naeem. Email: \texttt{muhammadnaeem@awkum.edu.pk}}

\begin{document}

\maketitle

\noindent\textbf{Abstract}

Graph-based recommender systems achieve reasonable performance by modeling user-item interactions as a bipartite graph and propagating collaborative signals via higher-order neighborhoods. However, the key issue of sparse interaction sensitivity and popularity bias in existing graph collaborative filtering and graph contrastive learning methods. More specifically, high-degree items generally participate in various ways and local subgraphs, making it hard to find whether an observed motif is really informative or only a consequence of node degree. To address this key limitation, we proposed a Degree-Null Motif Surprisal Closure model for recommendation. This method evaluates motif closures against a degree-expected null expectation and retains only those closures that are surprising beyond popularity effects.
Furthermore, a sparse motif-enhanced graph view is formed from retained closures and integrated with a LightGCN-style recommendation backbone. Furthermore, it is optimized with a ranking loss and graph contrastive regularization. The proposed method preserves useful higher-order motif signals while reducing noisy signals from popular items with the help of comparing each and every motif structure with a degree-calibrated model. 

\vspace{0.5em}
\noindent\textit{Keywords:} collaborative filtering, degree-null model, graph contrastive learning, motif closure, network motifs, recommender systems. 

\noindent\rule{\textwidth}{0.4pt}

\section{Introduction}

Recommender systems play a key role in helping users recognize the similar items from a large candidate space. In real-world applications, user preferences are not clearly available but are obtained from implicit feedback. These can be item ratings, item purchasing, subscriptions and/or even selections. However, these interaction data are generally sparse, as each user interact with only a small portion of the available items.  This task becomes more complex when user histories are not long, item popularity is highly unevenly distributed while the long-tail items receive little attention, thus it make it very difficult to accurately recommend.

For this, graph-based collaborative filtering contributes an effective and robust framework for this kind of problem. A bipartite graph, in which users and items are two types of nodes and the edges are observed interactions in a recommendation dataset. Graph neural collaborative filtering methods get knowledge from user and item embeddings by propagating signals using the interaction network \citep{wang2019ngcf}. 
This capable the model to build collaborative signals apart from direct interactions.
LightGCN simplifies this approach with excluding feature transformations and nonlinear activations; thereby neighborhood aggregation is the key factor for graph collaborative filtering \citep{he2020lightgcn}. As of its simple architectural design and strong experimental performance, the model has become a common backbone and is well known for graph recommendation. All these graphs are not capable enough to differentiate among the popular higher-order structures, and those that are only appears as of nodes degree.

Though graph collaborative filtering is very effective and powerful as of user-item interactions, however, it is affected and biased by the graph structures. The items that are Popular, have high degrees and thus it appears in many multi-hop paths, local neighbourhoods, and motif instances. During message passing on the graph, these items can continuously impact most of the user representations; thus, it may increase the popularity bias and reduce the model's performace to recognise insightful long-tail interactions. This problem become more important when higher-order structural patterns are used, such as motifs; the popular nodes still dominate. This is because popular nodes are appear in more motifs due to the natural appearance of interactions. This means that the high motif counts do not always indicate that the patterns are truly meaningful or more important. This is simply because the raw motif counts often increase with node degree.

Graph contrastive learning has been introduced to enhance recommendation performance under data sparsity. 
The existing approaches like SimGCL, SGL, NCL and SelfCF enhance representation learning by building extra graph or embedding views \citep{wu2021sgl,lin2022ncl,yu2022simgcl,zhou2023selfcf}. These approaches enhances robustness and reduce sparsity of learned representations. But it still depends on random dropout, noise in embeddings and interactions among nodes and edges to build augmented views. These approaches are extremely useful, howerver, it has still limitations that not clearly find which higher-order graph structures are truly informative for recommendation. 
All these approaches can minimise the sparsity problems and enhance representation quality; however, their auxiliary views are usually random, generic, or only connected, which is not direct enough to interpret graph structure.

Network motifs are small repeated connections and a more structural way to describe informative graph views. A motif is a small local subgraph pattern that can build higher-order relationships in a network \citep{milo2002network}. In recommendation, motif-based approaches can build co-preference, co-consumption, and local closure structures that are not appear from first-order adjacency alone. MotifGCN utilised motif adjacency matrices into graph collaborative filtering \citep{zhang2025motifgcn}.

However, motif frequency alone is not a reliable measure of usefulness, as the items that popular, are construct many interactions. Therefore, a high-degree item can be present in many motifs simply because of these interactions. Therefore, a motif-enhanced recommender should capable of differentiating structurally surprising motif closures from those expected under the graph's degree distribution. The key question is not only about the existence of a motif, but whether it occurs more frequently than expected after taking into account the popularity and degree effects.

To address this limitation, we propose a method that calibrates observed motif closures with a degree- null expectation. Instead of treating the frequent motifs directly as informative, the proposed method assigns a high edge weight to the motif closure only when there is evidence that is unlikely to be produced by degree effects alone. Then the selected closures form a sparse degree-null motif graph, which serves as a refined structural view for graph propagation and contrastive learning.

The method is evaluated using various benchmark datasets to examine its generality having different sparsity levels and popularity biases.

The main contributions of this work are summarised as follows.
\begin{enumerate}
    \item We introduce a degree-calibrated motif surprisal mechanism that recognize the important higher-order motif closures from popularity-driven motif frequency.
    \item We construct a sparse motif-enhanced propagation graph by selecting only closures that are generated under a degree- null expectation.
    \item We incorporate the degree-null motif graph with a LightGCN-style backbone and optimise the model using a pairwise ranking objective with graph contrastive regularisation.
    \item We use a general evaluation protocol using standard top-$K$ recommendation metrics, including Recall@$K$, and NDCG@$K$.
\end{enumerate}

\section{Literature Review}

\subsection{GNN for Recommendation}
In advanced recommender systems, GNNs play a key role as they model user-item interactions viewed as connected in a graph rather than separately treated. In
graph collaborative filtering, user-item interactions are constructed as a bipartite graph and representations are learned by aggregating information from nodes and edges. NGCF developed a graph neural propagation into collaborative filtering that injects higher-order interactions into user-item embeddings \citep{wang2019ngcf}.
Graph contrastive learning is one of the hotspots in recommender systems as it can create extra self-supervised signals from sparse interaction data. SGL is a representative graph contrastive recommendation method that constructs multiple graph views using node dropout, edge dropout, and random walk perturbation, and then maximises the agreement between representations learned from these views \citep{wu2021sgl}. This approach enhances robustness by encouraging node embeddings to remain consistent under multiple structural perturbations.

SimGCL simplifies the contrastive learning process by avoiding explicit graph augmentation. It adds controlled noise directly to the embedding space and treats the perturbed embeddings as contrastive views \citep{yu2022simgcl}. This design reduces augmentation cost while maintaining strong recommendation performance. SelfCF also follows a simple self-supervised direction by perturbing latent embeddings from collaborative filtering backbones and learning from positive embedding pairs \citep{zhou2023selfcf}.

These methods demonstrate the value of self-supervision for recommendation, but their view construction is not explicitly grounded in meaningful local graph patterns. Random perturbation and embedding noise can improve robustness, yet they do not explain which higher-order relations should be preserved due to the node degree.


\subsection{Graph Contrastive Learning for Recommendation}

Graph contrastive learning has become one of the most popular approaches in recommender systems as it gives self-supervised structure from sparse interacted data. The key idea is to make various versions of the same graph or embedding space and train the learned representations across these versions. Thus, it helps in reducing sparsity issues and improving robustness. 

The current study differs by building its supporting view using degree-corrected motif closures. Thus, using the second view add a structurally interpretable graph, not just studying a random or purely embedding-level augmentation.

\subsection{Approaches that are guided by Structured and Semantic Augmentations}

Another work can improves graph contrastive recommendation by using structured or semantic information to construct augmented views. NCL introduces neighbourhood-enriched contrastive learning by considering structural neighbours and semantic neighbours in the embedding space \citep{lin2022ncl}. This allows the model to exploit potential node relatedness beyond directly observed interactions.

Structured-view methods are helpful as various graph views may capture different types of collaborative evidence. The original graph view shows actual behavior, while an augmented view can show semantic similarity such as users/items, denoised relations, or higher-order graph patterns. The contrastive learning becomes more meaningful than utilizing just a structured view and aligns complementary sources of recommendation evidence in a contrastive task.

In many contrastive models, the new view is build using random dropping of edge/nodes to embeddings, and it is useful in training; however, the view byself may not be clear about its structural meaning. This makes the augmented view both interpretable and popularity-aware.
While in our proposed method, we use a motif-based view called degree-corrected motif closures, in which it initially check whether the motif-based candidate edges are significant after using node degree/popularity. Then, only those chosen motif closure are added to build another new graph view.
\subsection{Graph Recommendation and Contrastive Learning for Motif-driven Techniques}

A local graph network give more detail structured to model using higher-order relations in complex networks \citep{milo2002network}. In recommender systems, motif-based links can enrich graph representation learning. It uses hypergraph convolution and contrastive learning to train various motif channels to build richer semantic links.  These local graph structure may give significant signals that are not learn by first-order user-item edges \citep{sun2022motifs}.

MotifGCN plug-in adjacency matrices build on motif-based graph collaborative filtering so that nodes can collect information from motif-induced neighbours rather than depend only on the original interaction graph \citep{zhang2025motifgcn}. 

However, motif-based recommendation must consider the effect of node degree. If a model directly uses raw motif frequency, high-degree nodes may dominate the motif graph. This can make the motif-enhanced view noisy and popularity-biased. The proposed DNMS addresses this limitation by applying a degree-enriched candidate link before motif closures are retained. Only motif closures with high surprisal are added to the propagation graph; thus, it produce more discriminative motif view and on rare rely on item popularity \citep{zhang2025motifgcn}. In the same way, the authors in \citep{lin2025msers} developed a method in session-based recommendation, and it reveals that higher-nodes enhanced GNNs using micro-links can improve the modeling of short-term item dependencies.

These studies reveal that inducing motifs can alleviate high-order structural information in recommendation graphs. Yet, they still rely on motif occurrence or motif adjacency. As a result, it can be adversely affected by node degree. The most important items appear naturally in various motif connections, as of many interactions. Therefore, using first-order motifs may arise popularity driven noise into the motif graph.

\subsection{Simplicial Complexes and Higher-Order Learning}

To model higher-order interactions, simplicial complexes provide a mathematical architecture broader than that for motif-based interactions. In simplicial complexes, the set of nodes of interactions is represented via higher-order simplices. Such as nodes, edges, triangles, and faces that can be modelled within the same structure. This makes differenciate the simiplicial complexes and is appropriate for embedding complex relationships that cannot be developed via pairwise edges.
In recent research, simplicial complexes and topological studies have highlighted the value of this direction. Simplicial Complex Neural Networks build simplicial complexes using direct and indirect graph information and learn representations across nodes, edges, and higher-order simplices \citep{wu2024scn}. 

Simplicial complexes with random-walk-based methods build higher-order walks using Hodge Laplacians, and thus they enhance GNNs' ability beyond node-to-node message passing \citep{zhou2023simplicialrw}. Simplicial-aware neural networks propose a scalable network that is efficient in reducing the computational complexity of simplicial models while keeping the higher-order structural information \citep{gurugubelli2024sann}. In the same way, the authors in \citep{hao2024hemgnn} reveal that simplex structures can enhance the performance of the models under sparse data. Moreover, the study showed that simplicial motifs significantly add contribution in performance of the model for higher-order link prediction \citep{yang2025simplicialmotif}.
Though all these studies showed that simplicial complex-based models are powerful, however, it also have challenges. Building stable higher-order complexes is not trivial, while data is sparse and there is the issue of popularity-skewed recommendation graphs. The node degree can dominate and influence the resulting complex if the higher-order relations are built using raw co-occurrence or motif frequency. In many studies, the simplicial models seek to overcome the learning of a complex, while overlooking the higher-order structure which is itself degree-enriched.
In summary, the existing motif-improved recommender models usually utilizes raw motifs or frequency-derived motif adjacency metrics. These raw motifs are adversely affected by user activity and popularity bias. These users and items are naturally present in various subgraphs. In the same way, approaches such as graph contrastive learning help in enhancing robustness, but due to depends on random or generic augmented views, the performance of the model may be affected. In addition, motif-based approaches develop a significant local structure, but one of the problems of raw motif frequency can suppress the node degree. Furthermore, the simplicial-based models help in building a richer architecture for higher-order structure; however, their significance relies on how to reliably construct it.
Motivated by these limitations, we introduced a mechanism called a degree-corrected motif closure. In this study, the motif evidence is compared with a degree-null expectation instead of directly working with degree motif closures as significant.

\section{Preliminaries}

\subsection{User-Item Interaction Graph}

In the current study, the users are denoted by $\mathcal{U}$ and items $\mathcal{I}$, respectively. The user-item interactions matrix $R_{ui}=1$, where $\mathbf{R}\in\{0,1\}^{|\mathcal{U}|\times|\mathcal{I}|}$ shows interactions that user $u$ has interacted with item $i$, and $R_{ui}=0$ otherwise. The bipartite graph interaction matrix defines a $G=(\mathcal{U}\cup\mathcal{I},\mathcal{E})$, furthermore $\mathcal{E}=\{(u,i)\mid R_{ui}=1\}$. The scoring function $\hat{y}_{ui}$ is used in the embedding recommendation task and ranks unobserved items for each user.

\subsection{Motifs in Recommendation Graphs}

In a bipartite graph, motifs embed local interaction structures. Such as, two users share two items in a rectangle motif, while a centered connected around a high-degree user or item can be represented using a star motif. Higher-order structures are provided by such interactions beyond individual edges. However, high-degree nodes can produce many motif instances randomly if the selection is not carefully controlled.

\subsection{Degree-Null Motif Enrichment}

The proposed DNMS method does not use raw motif frequency directly. Instead, it introduces a degree-null motif enrichment mechanism that evaluates whether a motif-supported user-item closure remains informative after accounting for the behaviour of user and item popularity. The key idea is to compare the observed higher-order closure evidence with the amount of closure evidence expected from node degrees alone. This separates genuinely enriched motif closures from closures that arise merely because popular items or highly active users participate in many local subgraphs.

To obtain this calibration baseline efficiently, we use a Chung--Lu \citep{chung2002connected} style expected-degree null reference. This keeps the user and item degrees in probability, not just as an exact fixed-degree sequence. It is noted that the null model is not the proposed recommendation method; it only provides the degree-aware reference against which motif closures are evaluated. 


For user $u$, let $d_u$ be the degree of user $ u$, and for item $i$, the degree of item is denoted by $d_i$, while the number of interactions that observed in the training graph are denoted by$m=|\mathcal{E}|$. The probability for a degree-null edge is defined as
\begin{equation}
p_{ui}
=
\min\left(1,\frac{d_u d_i}{m}\right).
\label{eq:degree_null_edge_probability}
\end{equation}
In the equation ~\eqref{eq:degree_null_edge_probability}, probability is not applied directly for the recommendation of items. It is only used to calculate and estimate the null support of candidate motif closures.  It is then filtered, weighted, and plugged into the recommendation graph via the proposed DNMS closure mechanism.

\begin{table}[!htbp]
\centering
\caption{Notation used in DNMS.}
\label{tab:notation}
\small
\begin{tabular}{ll}
\toprule
Symbol & Definition \\
\midrule
$\mathcal{T}$ & Motif templates set \\
$t$ & Single motif template \\
$\Omega_t(u,i)$ & Type $t$ open motif instances completed by candidate edge $(u,i)$ \\
$\omega$ & Single open motif instance \\
$c_t(u,i)$ & For pair $(u,i)$, the observed count/support of motif template $t$  \\
$\mu_t(u,i)$ &   Under the degree-corrected null model, the count of expected motif-support \\
$q_{\omega}$ & Null probability of motif instance $\omega$ \\
$\alpha_t$ & Fixed weight or learnable of motif template $t$ \\
$\gamma_t$ & Motif template enrichment threshold $t$ \\
$\epsilon$ & Smoothing constant \\
$\rho$ & Closure retained ratio per user \\
$\eta$ & Closure matrix weight $C$ in the motif-enhanced adjacency \\
$C$ & Closure matrix of sparse retained  \\
$z_x$ & From the original graph, node representation $x$  \\
$z_x^{DN}$ & From the degree-null motif graph,  node representation $x$  \\
$\mathcal{B}$ & Mini-batch in contrastive loss \\
$\Theta$ & All trainable parameters \\
\bottomrule
\end{tabular}
\end{table}

\section{Methodology}

\subsection{Framework}

The main theme of the current studies is not to treat that all motifs are not give an equal information. The method first check the candidate user-item closure is alleviated by local motifs, as compared expect from the degrees of tangled users and items. Therefore, this DNMS enhances the model to classify fundamentally impoertant candidates link to candidates link, which are basically influenced by the popularity of users' activity. 

In the current study, three main components occur. First, a raw interaction graph is constructed from the observed user-item matrix. Second, with the help of a degree-null surprisal score, it computes and corrects motif closure evidence. Third, an additional motif-enhanced graph view is constructed using the retained motif closures. Then the raw graph view and the degree-null motif view are optimised jointly using supervised ranking and contrastive learning.

\subsection{Recommendation Backbone}

The matrix encoding of user-item interaction is defined as \citep{he2020lightgcn}:
\begin{equation}
\mathbf{A}=
\begin{bmatrix}
\mathbf{0} & \mathbf{R}\\
\mathbf{R}^{\top} & \mathbf{0}
\end{bmatrix}.
\end{equation}
Let the diagonal $\mathbf{D}$ be the degree matrix $\mathbf{A}$. The normalised symmetric adjacency matrix is:
\begin{equation}
\hat{\mathbf{A}}=\mathbf{D}^{-\frac{1}{2}}\mathbf{A}\mathbf{D}^{-\frac{1}{2}}.
\end{equation}
The rule for the embedding propagation is as follows:
\begin{equation}
\mathbf{E}^{(l+1)}=\hat{\mathbf{A}}\mathbf{E}^{(l)}.
\end{equation}
The final user/item representation is computed by taking the mean of embeddings from all propagation layers:
\begin{equation}
\mathbf{e}_{x}=\frac{1}{L+1}\sum_{l=0}^{L}\mathbf{e}_{x}^{(l)}.
\end{equation}
For user $u$ and item $i$, the predicted preference score is:
\begin{equation}
\hat{y}_{ui}=\mathbf{e}_{u}^{\top}\mathbf{e}_{i}.
\end{equation}

\newtheorem{proposition}{Proposition}
\theoremstyle{remark}
\newtheorem{remark}{Remark}

\begin{proposition}[Degree-Calibrated Motif Enrichment]
Let $c_t(u,i)$ be the observed support count of motif template $t$ for a candidate user-item pair $(u,i)$, and let $\mu_t(u,i)$ be its expected support under the degree-null model. For $\epsilon=0$, the enrichment score
\begin{equation}
r_t(u,i)
=
\log\frac{c_t(u,i)}{\mu_t(u,i)}
\label{eq:degree_null_log_enrichment_no_smoothing}
\end{equation}
is invariant to common multiplicative scaling of both the observed and expected motif counts. That is, for any $a>0$,
\begin{equation}
\log\frac{a c_t(u,i)}{a\mu_t(u,i)}
=
\log\frac{c_t(u,i)}{\mu_t(u,i)}.
\label{eq:scale_invariance}
\end{equation}
\end{proposition}

\begin{proof}
If a motif count increases only because the user or item has a high degree, then the observed motif support and its degree-null expectation increase proportionally. Hence, replacing $c_t(u,i)$ and $\mu_t(u,i)$ by $a c_t(u,i)$ and $a\mu_t(u,i)$ does not change their ratio. Therefore, the score remains unchanged under degree-driven proportional inflation. In contrast, when the observed support grows faster than its degree-null expectation, the ratio $c_t(u,i)/\mu_t(u,i)$ becomes larger than one, and the enrichment score becomes positive. Thus, the score suppresses motif evidence that is explainable by popularity alone and preserves motif evidence that is enriched beyond the degree-null baseline.
\end{proof}

\begin{remark}
The term ``invariance'' is used here in the degree-calibrated sense: the score is unchanged under proportional inflation of observed and expected motif support. It does not imply exact invariance under all graph perturbations.
\end{remark}

\subsection{Degree-Null Motif Closure}

Let $\mathcal{T}$ denote the set of motif templates used to construct higher-order closure evidence. For each motif template $t\in\mathcal{T}$ and candidate user-item pair $(u,i)$, let $\Omega_t(u,i)$ denote the set of open motif instances of type $t$ that would be completed if the candidate edge $(u,i)$ were added.

For an open motif instance $\omega\in\Omega_t(u,i)$, the null probability of the observed supporting edges is defined as
\begin{equation}
q_{\omega}
=
\prod_{(a,b)\in \omega \setminus \{(u,i)\}}
p_{ab},
\label{eq:motif_instance_null_probability}
\end{equation}
where $p_{ab}$ is computed using Eq.~\eqref{eq:degree_null_edge_probability}.

The observed motif-support count is
\begin{equation}
c_t(u,i)
=
\sum_{\omega\in\Omega_t(u,i)}
\mathbb{I}
\left[
\omega\setminus\{(u,i)\}\subseteq \mathcal{G}_{\mathrm{train}}
\right],
\label{eq:observed_motif_support}
\end{equation}
where $\mathcal{G}_{\mathrm{train}}$ shows the training interaction graph.

In a candidate user--item pair $(u,i)$, each motif instance $\omega \in \Omega_t(u,i)$ has a set of supporting observed edges $E_\omega$, removing the candidate edge $(u,i)$.  Each supporting edge $(a,b)$ has probability, using the expected-degree null reference model:
\begin{equation}
p_{ab} = \frac{d_a d_b}{m},
\end{equation}
where $d_a$ and $d_b$ denotes the degrees of nodes $a$ and $b$, respectively, while $m$ represent the number of observed edges. Thus, the expected contribution of an open motif instance $\omega$ is

\begin{equation}
q_\omega = \prod_{(a,b)\in E_\omega} p_{ab},
\end{equation}
and for candidate pair  $(u,i)$, the expected motif support is:
\begin{equation}
\mu_t(u,i)
=
\sum_{\omega \in \Omega_t(u,i)} q_\omega
=
\sum_{\omega \in \Omega_t(u,i)}
\prod_{(a,b)\in E_\omega}
\frac{d_a d_b}{m}.
\label{eq:expected_motif_support}
\end{equation}

This value is not a p-value. It is the expected motif support under an independent expected-degree reference model.

The degree-null motif enrichment score is then defined as
\begin{equation}
r_t(u,i)
=
\log
\frac{c_t(u,i)+\epsilon}
{\mu_t(u,i)+\epsilon},
\label{eq:degree_null_log_enrichment}
\end{equation}
where $\epsilon>0$ is a small smoothing constant. A positive value of $r_t(u,i)$ indicates that the candidate closure occurs more often than expected under the degree-null model.

\begin{remark}
The reported DNMS results use the degree-null log-enrichment score in Eq.~\eqref{eq:degree_null_log_enrichment}. A Poisson-tail score can be used as an alternative when formal hypothesis testing is required:
\[
\psi_t(u,i)
=
-\log \Pr[X\ge c_t(u,i)],
\qquad
X\sim \mathrm{Poisson}(\mu_t(u,i)).
\]
However, this Poisson-tail score is not the score used to produce the reported experimental results in this paper.
\end{remark}

The final closure score combines all motif templates:
\begin{equation}
s_{ui}
=
\sum_{t\in\mathcal{T}}
\alpha_t
\left[
r_t(u,i)-\gamma_t
\right]_+ ,
\label{eq:final_closure_score}
\end{equation}
where $\alpha_t$ is the weight of motif template $t$, $\gamma_t$ is the motif-specific enrichment threshold, and $[x]_+=\max(x,0)$.

In this work, candidate closures are generated from open bipartite user-item motifs in the training graph. The main motif template is the rectangle-cell closure, where two users share one or more items and the missing user-item edge completes a higher-order co-preference cell. Observed training edges are excluded from the candidate closure set, because the closure matrix $\mathbf{C}$ is used to add only new motif-supported recommendation evidence. Validation and test interactions are never used when constructing $\Omega_t(u,i)$, $c_t(u,i)$, $\mu_t(u,i)$, or $\mathbf{C}$.

For each user $u$, the candidate items are ranked by $s_{ui}$, and only the top $\rho$ proportion of candidate closures is retained. Thus, $\rho\in(0,1]$ controls the sparsity of the closure matrix $\mathbf{C}$.

\subsection{Motif-Closed Graph Propagation}

The retained closure scores form a sparse closure matrix $\mathbf{C}\in\mathbb{R}^{|\mathcal{U}|\times|\mathcal{I}|}$, where
\[
C_{ui}
=
\begin{cases}
s_{ui}, & \text{if } (u,i) \text{ is retained after top-}\rho \text{ sparsification},\\
0, & \text{otherwise}.
\end{cases}
\]
The degree-null motif-enhanced adjacency matrix is then defined as
\begin{equation}
\mathbf{A}_{\mathrm{DN}}
=
\begin{bmatrix}
\mathbf{0} & \mathbf{R}+\eta\mathbf{C}\\
(\mathbf{R}+\eta\mathbf{C})^{\top} & \mathbf{0}
\end{bmatrix},
\label{eq:degree_null_adjacency}
\end{equation}
where $\eta$ controls the contribution of retained motif closures. After symmetric normalization, the motif-view propagation rule is:
\begin{equation}
\mathbf{E}_{\mathrm{DN}}^{(l+1)}=\hat{\mathbf{A}}_{\mathrm{DN}}\mathbf{E}_{\mathrm{DN}}^{(l)}.
\end{equation}
The original graph view preserves directly observed interactions, while the degree-null motif view adds only retained motif-supported closures. Since the closure matrix is constructed after degree-null calibration, the additional view is less dominated by high-degree users or popular items than a raw motif-count graph.

\subsection{Motif-Guided Graph Contrastive Learning}

The objective of supervised recommendation is Bayesian Personalized Ranking (BPR) \citep{rendle2009bpr}. For each training triplet $(u,i,j)$, where interacted item represented by $i$ and not interacted item $j$ for user $u$, the ranking loss can be define is:
\begin{equation}
\mathcal{L}_{rec}=-\sum_{(u,i,j)}\log\sigma(\hat{y}_{ui}-\hat{y}_{uj}).
\end{equation}

To align the original structural motif view and the degree-null motif view, the proposed method utilises an InfoNCE-style contrastive loss:
\begin{equation}
\mathcal{L}_{cl}
=-\sum_{x\in\mathcal{U}\cup\mathcal{I}}
\log
\frac{\exp(\mathrm{sim}(\mathbf{z}_{x},\mathbf{z}_{x}^{\mathrm{DN}})/\tau)}
{\sum_{y\in\mathcal{B}}\exp(\mathrm{sim}(\mathbf{z}_{x},\mathbf{z}_{y}^{\mathrm{DN}})/\tau)},
\end{equation}
where $\mathbf{z}_{x}$ denotes the representation of node $x$ learned from the original interaction graph, $\mathbf{z}_{x}^{\mathrm{DN}}$ denotes the representation of the same node learned from the degree-null motif-enhanced graph, $\mathcal{B}$ is the mini-batch of users and items used for contrastive learning, $\tau$ is the temperature parameter, and $\mathrm{sim}(\cdot,\cdot)$ denotes cosine similarity.

The final objective is:
\begin{equation}
\mathcal{L}
=
\mathcal{L}_{rec}
+
\lambda\mathcal{L}_{cl}
+
\beta\|\Theta\|_2^2,
\label{eq:final_objective}
\end{equation}
where $\lambda$ controls the contrastive learning strength, $\beta$ is the regularization coefficient, and $\Theta$ denotes all trainable parameters.

\begin{figure}[!t]
\centering
\includegraphics[width=\textwidth, trim=1cm 21cm 1cm 2cm, clip]{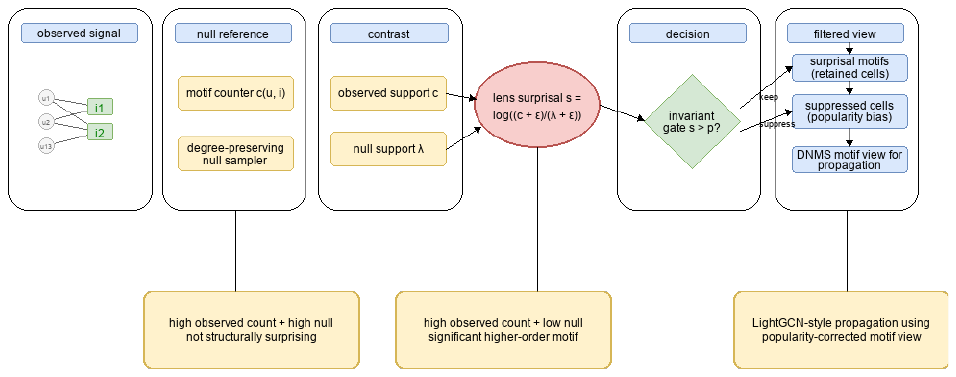}
\caption{Illustration of Degree-Null motif closures.}
\label{fig:fig1}
\end{figure}

\FloatBarrier

\subsection{Training and Evaluation Protocol}

To avoid information leakage, all motif closures and the degree-null closure matrix $\mathbf{C}$ are constructed only from the training graph $\mathcal{G}_{\mathrm{train}}$. Validation and test interactions are not used when computing motif-support counts, expected null counts, retained closures, or the motif-enhanced adjacency matrix.

During training, for each observed interaction $(u,i)$, an unobserved item $j$ is sampled as a negative item for user $u$. During evaluation, all items that appear in the training set for the target user are removed from the candidate ranking list. The model performance is evaluated using Recall@$K$ and NDCG@$K$ at $K=\{5,10,20,  and 40\}$.

\begin{figure}[!htbp]
\centering
\includegraphics[width=\textwidth, trim=1cm 19cm 1cm 2cm, clip]{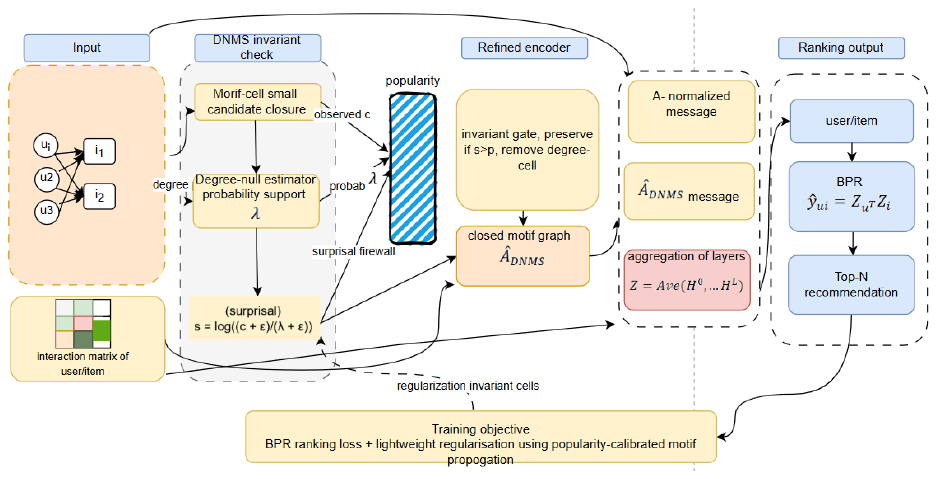}
\caption{Architecture of degree-null motif closures recommendation framework.}
\label{fig:fig2}
\end{figure}

\FloatBarrier
In the current study, the experiments were conducted on:  Amazon-Kindle, Douban-Book, Amazon-Book, iFashion and MashupAPI, which are used for evaluation of the proposed method with baseline models. These datasets represent different numbers of nodes and edges, which makes it a robust comparison; the parameters are kept the same for the comparison models.
Relative improvement is computed as:
\begin{equation}
\mathrm{Improve}
=
\left(
\frac{\mathrm{Score}_{\mathrm{DNMS}}}
{\mathrm{Score}_{\mathrm{Baseline}}}
-
1
\right)
\times 100\%.
\label{eq:relative_improvement}
\end{equation}

\FloatBarrier
\subsection{Experimental setup}
\subsubsection{Experimental settings}
In this study, five benchmark datasets were used for the comparison of the proposed method with baseline models. These datasets are Douban-Book \citep{cui2015doubanbook}, iFashion \citep{chen2019pog}, Amazon-Kindle \citep{he2020lightgcn}, Amazon-Book \citep{yu2023xsimgcl} and MashupAPI \citep{wu2021mashup}
We adopt the previous study \citep{abdollahpouri2021user} and for calculating inequality in the distribution of items, the Gini coefficient is used. Furthermore, popularity inequality is quantified for users and items. The datasets are divided into training, and testing having ratio 80 and 20 percent respectively. For the evaluation of the models, using commonly adopted Recall@$K$ and NDCG@$K$ are used for $K=\{5,10,20,40\}$. The results are demonstrated over the mean of total five experimental runs.
The summary statistics of the datasets are given in Table~\ref{tab:dataset_statistics}

\begin{table}[H]
\centering
\caption{Datasets summary statistics.}
\label{tab:dataset_statistics}
\begin{adjustbox}{max width=\textwidth}
\begin{tabular}{lrrrrrr}
\toprule
Benchmark dataset & Users & Items & Interactions & degree of connectivity & User-Gini coefficient & Item-Gini coefficient \\
\midrule
Douban-Book   & 12,859  & 22,294 & 598,420   & 0.00209 & 0.6240 & 0.6455 \\
iFashion      & 300,000 & 81,614 & 1,607,813 & 0.00007 & 0.3569 & 0.7666 \\
Amazon-Kindle & 138,333 & 77,801 & 1,909,965 & 0.00014 & 0.5426 & 0.5422 \\
Amazon-Book   & 52,643  & 91,599 & 2,984,108 & 0.00062 & 0.4468 & 0.4617 \\
MashupAPI     & 5,723   & 1,170  & 11,005    & 0.00164 & 0.3573 & 0.8143 \\
\bottomrule
\end{tabular}
\end{adjustbox}
\end{table}

\subsubsection{Baselines}

The following models are used as baselines for comparison with the proposed method.
\begin{itemize}
    \item For the enrichment of neighbourhood information, the model NCL \citep{lin2022ncl} upgrades graph collaborative filtering.
    \item Collaborative filtering is improved in the self-supervised framework model called SelfCF \citep{zhou2023selfcf}, in which the output embedding is obtained without negative sampling.
    \item The simplified form of GCN is LightGCN \citep{he2020lightgcn} in recommendation. The node embedding is preserved, which forms a linear propagation. The non-linear activation function and feature transformations are removed in the model framework.
    \item The self-supervised model called SGL was developed in  \citep{wu2021sgl}, which randomly drops links or vertices and builds views.

    \item SimGCL \citep{yu2022simgcl} is a simple graph contrastive learning for recommendation. It basically skips graph augmentation like node and edge dropout. This model creates contrastive views by adding balanced noise to the user and item embeddings. Then the robustness and uniformity are enhanced by fusing the recommendation and contrastive loss.
    
    \item In one of the recent studies, the model GDMSR \citep{zhang2025graph} denoises the bipartite graph of user-item to find the higher-order collaborative structure.
\end{itemize}

\subsubsection{Hyperparameter Tunings}

For a fair comparison, the common recommendation hyperparameters are kept consistent across models whenever possible. The embedding size, batch size, and number of graph propagation layers are set to $32$, $4096$, and $2$, respectively. For DNMS, the learning rate is searched from $\{10^{-4},10^{-3},10^{-2}\}$, and the $\ell_2$ regularization coefficient is searched from $\{10^{-5},10^{-4},10^{-3}\}$. In the current study, we tuned CL coefficient over $\{0, 0.01,0.02,0.03,0.05,1\}$. The temperature parameter in the InfoNCE loss is fixed to $\tau=0.2$.

The parameters related to closure remain constant while observing the sensitivity analysis $\lambda$. Furthermore, the closure sparsification is tuned using projection \texttt{\_topk} and \texttt{min\_common}, which retain the top-ranked closure candidates and skip the weak interactive motifs. In the same way, the closure contribution weight $\eta$ is kept constant. The motif-specific threshold $gamma_t$ is used as an enrichment cutoff for the log observed-to-expected score in Eq.~\eqref{eq:degree_null_log_enrichment}. After the selection and setting of closure construction, these remain fixed while observing the sensitivity study on contrastive learning $\lambda$= $\{0, 0.01,0.02,0.03,0.05, and 1.0\}$.

\subsubsection{Performance metrics and comparison}

The proposed model is compared with the baseline models as reported in table~\ref{tab:table3}. The proposed model initially encounters motif closures that are surprising after degree calibration before constructing the motif-enhanced graph view. It retains only the degree enrich by examining the node-degree effect. Thus, the proposed DNMS preserves the significant higher-order simplices while reducing the noise of popularity-driven motifs.  The proposed model is distinguished by these properties from the baseline models. When evaluated on the five benchmark datasets, overall, on average, the proposed DNMS performed better than the other baselines. 
\FloatBarrier



\begin{table*}[!t]
\centering
\caption{Performance comparison of DNMS against baseline models.}
\label{tab:table3}
\scriptsize
\setlength{\tabcolsep}{3pt}
\renewcommand{\arraystretch}{1.08}
\resizebox{\textwidth}{!}{%
\begin{tabular}{llccccccccc}
\toprule
Dataset & Model & R@5 & N@5 & R@10 & N@10 & R@20 & N@20 & R@40 & N@40 & Avg. impr. \\
\midrule

\multirow{8}{*}{Douban-Book} 
& NCL      & 0.05934 & 0.11001 & 0.09321 & 0.11001 & 0.12890 & 0.12015 & 0.19203 & 0.12432 & \\
& SelfCF   & 0.03169 & 0.06200 & 0.05605 & 0.06241 & 0.08648 & 0.06894 & 0.13594 & 0.08555 & \\
& LightGCN & 0.05125 & 0.09901 & 0.08400 & 0.09791 & 0.12640 & 0.09912 & 0.19002 & 0.11763 & \\
& SGL      & 0.02765 & 0.04422 & 0.05162 & 0.04553 & 0.07056 & 0.05042 & 0.09105 & 0.04999 & \\
& SimGCL   & 0.04712 & 0.07498 & 0.06791 & 0.07701 & 0.09914 & 0.08171 & 0.12354 & 0.09344 & \\
& GDMSR    & 0.03105 & 0.05572 & 0.04800 & 0.05646 & 0.07560 & 0.06170 & 0.13110 & 0.08530 & \\
& DNMS     & \cellcolor[HTML]{DDEBF7}\textbf{0.06877} & \cellcolor[HTML]{DDEBF7}\textbf{0.11922} & \cellcolor[HTML]{DDEBF7}\textbf{0.10392} & \cellcolor[HTML]{DDEBF7}\textbf{0.11900} & \cellcolor[HTML]{DDEBF7}\textbf{0.15064} & \cellcolor[HTML]{DDEBF7}\textbf{0.12782} & \cellcolor[HTML]{DDEBF7}\textbf{0.20901} & \cellcolor[HTML]{DDEBF7}\textbf{0.14487} & \\
\rowcolor[HTML]{EAF4FB}
& DNMS vs Average Baseline & $\uparrow$ 66.31\% & $\uparrow$ 60.41\% & $\uparrow$ 55.57\% & $\uparrow$ 58.90\% & $\uparrow$ 53.96\% & $\uparrow$ 59.10\% & $\uparrow$ 45.20\% & $\uparrow$ 56.27\% & $\uparrow$ 56.96\% \\

\midrule
\multirow{8}{*}{iFashion}
& NCL      & 0.02528 & 0.01585 & 0.03791 & 0.02253 & 0.05853 & 0.02687 & 0.08973 & 0.03408 & \\
& SelfCF   & 0.02498 & 0.01678 & 0.04022 & 0.02110 & 0.06362 & 0.02822 & 0.09907 & 0.03575 & \\
& LightGCN & 0.03416 & 0.02238 & 0.05408 & 0.02899 & 0.08237 & 0.03806 & 0.12009 & 0.04457 & \\
& SGL      & 0.03996 & 0.02773 & 0.06100 & 0.03389 & 0.08959 & 0.04250 & \cellcolor[HTML]{DDEBF7}\textbf{0.12943} & 0.05088 & \\
& SimGCL   & 0.03728 & 0.02614 & 0.05620 & 0.03252 & 0.08198 & 0.03959 & 0.11571 & 0.04625 & \\
& GDMSR    & 0.01350 & 0.00950 & 0.02020 & 0.01100 & 0.02990 & 0.01420 & 0.04470 & 0.01720 & \\
& DNMS     & \cellcolor[HTML]{DDEBF7}\textbf{0.04062} & \cellcolor[HTML]{DDEBF7}\textbf{0.02832} & \cellcolor[HTML]{DDEBF7}\textbf{0.06145} & \cellcolor[HTML]{DDEBF7}\textbf{0.03529} & \cellcolor[HTML]{DDEBF7}\textbf{0.08961} & \cellcolor[HTML]{DDEBF7}\textbf{0.04269} & 0.12719 & \cellcolor[HTML]{DDEBF7}\textbf{0.05091} & \\
\rowcolor[HTML]{EAF4FB}
& DNMS vs Average Baseline & $\uparrow$ 39.14\% & $\uparrow$ 43.54\% & $\uparrow$ 36.75\% & $\uparrow$ 41.13\% & $\uparrow$ 32.43\% & $\uparrow$ 35.21\% & $\uparrow$ 27.46\% & $\uparrow$ 33.55\% & $\uparrow$ 36.15\% \\

\midrule
\multirow{8}{*}{Amazon-Kindle}
& NCL      & 0.05055 & 0.04328 & 0.08059 & 0.05378 & 0.12129 & 0.06626 & 0.17042 & 0.07932 & \\
& SelfCF   & 0.01915 & 0.01632 & 0.03085 & 0.02045 & 0.05055 & 0.02635 & 0.07956 & 0.03393 & \\
& LightGCN & 0.07224 & 0.06478 & 0.10752 & 0.07673 & 0.15187 & 0.09029 & 0.20721 & 0.10493 & \\
& SGL      & 0.06221 & 0.05525 & 0.09735 & 0.06720 & 0.14249 & 0.08091 & 0.19978 & 0.09619 & \\
& SimGCL   & 0.06732 & 0.05973 & 0.10175 & 0.07142 & 0.14478 & 0.08425 & 0.19741 & 0.09814 & \\
& GDMSR    & 0.03410 & 0.03610 & 0.04720 & 0.03938 & 0.06450 & 0.04410 & 0.08640 & 0.04990 & \\
& DNMS     & \cellcolor[HTML]{DDEBF7}\textbf{0.09059} & \cellcolor[HTML]{DDEBF7}\textbf{0.08343} & \cellcolor[HTML]{DDEBF7}\textbf{0.12892} & \cellcolor[HTML]{DDEBF7}\textbf{0.09605} & \cellcolor[HTML]{DDEBF7}\textbf{0.17514} & \cellcolor[HTML]{DDEBF7}\textbf{0.11003} & \cellcolor[HTML]{DDEBF7}\textbf{0.23076} & \cellcolor[HTML]{DDEBF7}\textbf{0.12478} & \\
\rowcolor[HTML]{EAF4FB}
& DNMS vs Average Baseline & $\uparrow$ 77.88\% & $\uparrow$ 81.73\% & $\uparrow$ 66.26\% & $\uparrow$ 75.19\% & $\uparrow$ 55.57\% & $\uparrow$ 68.34\% & $\uparrow$ 47.17\% & $\uparrow$ 61.91\% & $\uparrow$ 66.76\% \\

\midrule
\multirow{8}{*}{Amazon-Book}
& NCL      & 0.01125 & 0.01910 & 0.02011 & 0.02155 & 0.03504 & 0.02742 & 0.05875 & 0.03638 & \\
& SelfCF   & 0.00722 & 0.01340 & 0.01302 & 0.01464 & 0.02222 & 0.01807 & 0.03712 & 0.02315 & \\
& LightGCN & 0.01096 & 0.01874 & 0.01945 & 0.02086 & 0.03417 & 0.02644 & 0.05744 & 0.03558 & \\
& SGL      & 0.01254 & 0.02135 & 0.02224 & 0.02388 & 0.03775 & 0.02984 & 0.06288 & 0.03927 & \\
& SimGCL   & \cellcolor[HTML]{DDEBF7}\textbf{0.01404} & 0.02352 & 0.02436 & 0.02593 & 0.04062 & \cellcolor[HTML]{DDEBF7}\textbf{0.03223} & 0.06454 & 0.04125 & \\
& GDMSR    & 0.01370 & \cellcolor[HTML]{DDEBF7}\textbf{0.02400} & 0.02340 & \cellcolor[HTML]{DDEBF7}\textbf{0.02600} & 0.03850 & 0.03160 & 0.06060 & 0.03990 & \\
& DNMS     & 0.01242 & 0.02082 & \cellcolor[HTML]{DDEBF7}\textbf{0.02437} & 0.02447 & \cellcolor[HTML]{DDEBF7}\textbf{0.04063} & 0.02979 & \cellcolor[HTML]{DDEBF7}\textbf{0.06470} & \cellcolor[HTML]{DDEBF7}\textbf{0.04141} & \\
\rowcolor[HTML]{EAF4FB}
& DNMS vs Average Baseline & $\uparrow$ 6.90\% & $\uparrow$ 4.00\% & $\uparrow$ 19.29\% & $\uparrow$ 10.51\% & $\uparrow$ 17.05\% & $\uparrow$ 7.93\% & $\uparrow$ 13.73\% & $\uparrow$ 15.28\% & $\uparrow$ 11.84\% \\

\midrule
\multirow{9}{*}{MashupAPI}
& NCL      & 0.31074 & 0.25295 & 0.37395 & 0.27463 & 0.43339 & 0.29127 & 0.51269 & 0.30873 & \\
& SelfCF   & 0.42679 & 0.32166 & 0.51525 & 0.35309 & 0.61338 & 0.37964 & 0.71066 & 0.40091 & \\
& LightGCN & 0.47359 & 0.36036 & 0.55444 & 0.38850 & \cellcolor[HTML]{DDEBF7}\textbf{0.63676} & 0.41112 & \cellcolor[HTML]{DDEBF7}\textbf{0.71339} & 0.42844 & \\
& SGL      & 0.04381 & 0.03088 & 0.05265 & 0.03381 & 0.06429 & 0.03679 & 0.08372 & 0.04124 & \\
& SimGCL   & 0.16452 & 0.13984 & 0.19503 & 0.15047 & 0.23203 & 0.16065 & 0.27537 & 0.16990 & \\
& GDMSR    & 0.25086 & 0.20389 & 0.26748 & 0.20972 & 0.29469 & 0.21684 & 0.36847 & 0.23252 & \\
& MGCN     & 0.46735 & 0.36203 & 0.54869 & 0.39044 & 0.62874 & 0.41228 & 0.70638 & 0.42966 & \\
& DNMS     & \cellcolor[HTML]{DDEBF7}\textbf{0.48399} & \cellcolor[HTML]{DDEBF7}\textbf{0.37876} & \cellcolor[HTML]{DDEBF7}\textbf{0.56002} & \cellcolor[HTML]{DDEBF7}\textbf{0.40535} & 0.62733 & \cellcolor[HTML]{DDEBF7}\textbf{0.42385} & 0.67817 & \cellcolor[HTML]{DDEBF7}\textbf{0.43534} & \\
\rowcolor[HTML]{EAF4FB}
& DNMS vs Average Baseline & $\uparrow$ 58.49\% & $\uparrow$ 58.61\% & $\uparrow$ 56.34\% & $\uparrow$ 57.58\% & $\uparrow$ 51.25\% & $\uparrow$ 55.45\% & $\uparrow$ 40.84\% & $\uparrow$ 51.51\% & $\uparrow$ 53.76\% \\

\midrule
\rowcolor[HTML]{FCE4D6}
\multirow{2}{*}{Overall}
& Average DNMS vs Best Baseline & $\uparrow$ 6.72\% & $\uparrow$ 6.13\% & $\uparrow$ 6.64\% & $\uparrow$ 7.08\% & $\uparrow$ 6.15\% & $\uparrow$ 4.79\% & $\uparrow$ 2.76\% & $\uparrow$ 7.44\% & $\uparrow$ 5.96\% \\
\rowcolor[HTML]{FCE4D6}
& Average DNMS vs Average Baseline & $\uparrow$ 49.74\% & $\uparrow$ 49.66\% & $\uparrow$ 46.84\% & $\uparrow$ 48.66\% & $\uparrow$ 42.05\% & $\uparrow$ 45.21\% & $\uparrow$ 34.88\% & $\uparrow$ 43.70\% & $\uparrow$ 45.09\% \\

\bottomrule
\end{tabular}%
}
\end{table*}

\FloatBarrier
Among the five benchmark datasets, in density interaction,  Douban-Book has the highest density, which indicates that it has a denser user-item relationship compared to other datasets. Many motifs are constructed around popular books in this type of graph.  Moreover, the dataset is highly skewed, as the value of the Gini coefficient is 0.65. In addition, the interactions of user-item are not normal. In the same way, the sparsest and most highly skewed dataset is iFashion, with low interaction and less user-item popularity. In this scenario, the construction of motifs can be easily dominated by popular items, which further affects the raw interaction of motifs. Therefore, the proposed method is the better choice for iFashion, as the model is framed in such a way that it filters the motif closures that are usually caused by node degree. The results in table~\ref{tab:table2} revealed that the proposed DNMS constructs a significant enriched graph view that is highly helpful, especially for severe sparseness and popularity imbalance of items and achieves significant results over the baseline using the iFashion dataset. \\  
Compared to the iFashion dataset, the Amazon-Kindle dataset has average user-item popularity noise and low interaction density. Therefore, the structure of motifs is comparatively less affected and dominated by high-popularity effects. In this case, the original graph already has useful signals. The proposed method again got better performance against the baseline models. This indicates that the proposed DNMS is most effective even if there is moderate and low interaction density among users and items. \\
Amazon-Book dataset is comparatively moderate and has low sparseness in interactions of users and items. It also contains a large item catalogue, and the distribution of popularity is more moderate compared to other extremely skewed datasets, though there is popularity noise. The proposed DNMS addresses this weakness and constructs motif closure filters using degree calibration. The beauty of the proposed method is that it only retains those closures that provide significant and useful structural evidence beyond node-degree effects. The proposed DNMS results indicate that the model is competitive and efficient on the Amazon-Book dataset. The model outperforms the baseline models on the performance metrics. This reveals that the degree-corrected motif closure is highly significant in a moderate popularity bias dataset. \\
MashupAPI dataset is service-oriented, having sparsity and dissimilar interactions. Useful higher-order structure can appear using the local closures series. Moreover, highly popular services build several motif observations as a result of abundance selection. The proposed DNMS achieves higher performance than the baseline models on the MashupAPI dataset. This shows that the proposed DNMS is capable of preserving informative service-related motif closures and overcoming the problem of noisy structure due to popularity bias. \\

\FloatBarrier

\begin{landscape}
\begin{table*}[t]
\centering
\caption{Coverage, long-tail coverage, and popularity bias comparison of DNMS against baseline models.}
\label{tab:coverage_bias}
\scriptsize
\setlength{\tabcolsep}{1.5pt}
\renewcommand{\arraystretch}{1.10}
\begin{tabular*}{\linewidth}{@{\extracolsep{\fill}}llrrrrrrrrrrrrr@{}}
\toprule
Dataset & Model & \multicolumn{3}{c}{$K=5$} & \multicolumn{3}{c}{$K=10$} & \multicolumn{3}{c}{$K=20$} & \multicolumn{3}{c}{$K=40$} & Avg. impr. \\
\cmidrule(lr){3-5}\cmidrule(lr){6-8}\cmidrule(lr){9-11}\cmidrule(lr){12-14}
& & Cov & LTC & PB & Cov & LTC & PB & Cov & LTC & PB & Cov & LTC & PB & \\
\midrule

\multirow{8}{*}{Douban-Book}
& NCL & 0.04831 & 0.04460 & 88.21 & 0.06470 & 0.06128 & 86.53 & 0.07981 & 0.07736 & 57.25 & 0.09088 & 0.08955 & \cellcolor[HTML]{DDEBF7}\textbf{40.53} & \\
& SelfCF & 0.00518 & 0.00157 & 343.33 & 0.00932 & 0.00285 & 286.25 & 0.01715 & 0.00582 & 224.49 & 0.03101 & 0.01253 & 164.75 & \\
& LightGCN & 0.00396 & 0.00185 & 317.35 & 0.00747 & 0.00397 & 257.60 & 0.01319 & 0.00777 & 203.37 & 0.02358 & 0.01477 & 164.88 & \\
& SGL & 0.11925 & 0.04952 & 88.47 & \cellcolor[HTML]{DDEBF7}\textbf{0.22203} & \cellcolor[HTML]{DDEBF7}\textbf{0.15018} & 70.59 & 0.03820 & 0.02854 & 56.69 & 0.06001 & 0.05172 & 45.93 & \\
& SimGCL & 0.06210 & 0.01885 & 133.03 & 0.09743 & 0.03541 & 103.27 & 0.15197 & 0.06936 & 78.49 & 0.23328 & 0.12887 & 59.88 & \\
& GDMSR & 0.00086 & 0.00000 & 1081.21 & 0.00162 & 0.00000 & 887.89 & 0.00266 & 0.00000 & 752.10 & 0.00531 & 0.00000 & 587.84 & \\
& DNMS & \cellcolor[HTML]{DDEBF7}\textbf{0.12947} & \cellcolor[HTML]{DDEBF7}\textbf{0.05001} & \cellcolor[HTML]{DDEBF7}\textbf{87.42} & 0.18387 & 0.08804 & \cellcolor[HTML]{DDEBF7}\textbf{69.79} & \cellcolor[HTML]{DDEBF7}\textbf{0.26046} & \cellcolor[HTML]{DDEBF7}\textbf{0.15147} & \cellcolor[HTML]{DDEBF7}\textbf{55.58} & \cellcolor[HTML]{DDEBF7}\textbf{0.36423} & \cellcolor[HTML]{DDEBF7}\textbf{0.25059} & 44.31 & \\
\rowcolor[HTML]{EAF4FB}
& DNMS vs Average Baseline & $\uparrow$ 224.13\% & $\uparrow$ 157.81\% & $\uparrow$ 74.43\% & $\uparrow$ 174.04\% & $\uparrow$ 108.22\% & $\uparrow$ 75.25\% & $\uparrow$ 415.80\% & $\uparrow$ 381.24\% & $\uparrow$ 75.70\% & $\uparrow$ 392.13\% & $\uparrow$ 405.49\% & $\uparrow$ 75.01\% & $\uparrow$ 213.27\% \\

\midrule
\multirow{8}{*}{iFashion}
& NCL & 0.02367 & 0.00126 & 211.11 & 0.03581 & 0.00319 & 170.32 & 0.05597 & 0.00863 & 132.45 & 0.08637 & 0.02088 & 100.84 & \\
& SelfCF & 0.00863 & 0.00030 & 312.22 & 0.01506 & 0.00126 & 238.87 & 0.02620 & 0.00369 & 178.89 & 0.04621 & 0.01026 & 132.41 & \\
& LightGCN & 0.00238 & 0.00029 & 375.93 & 0.00415 & 0.00058 & 317.71 & 0.00763 & 0.00141 & 267.97 & 0.01302 & 0.00319 & 216.38 & \\
& SGL & 0.02340 & 0.00000 & 242.32 & 0.03325 & 0.00005 & 199.62 & 0.04734 & 0.00015 & 162.71 & 0.06795 & 0.00103 & 130.02 & \\
& SimGCL & 0.02702 & 0.00000 & 229.25 & 0.03762 & 0.00000 & 190.97 & 0.05204 & 0.00000 & 157.85 & 0.07206 & 0.00002 & 128.34 & \\
& GDMSR & 0.00314 & 0.00000 & 595.96 & 0.00396 & 0.00000 & 550.45 & 0.00538 & 0.00000 & 490.93 & 0.00723 & 0.00000 & 433.64 & \\
& DNMS & \cellcolor[HTML]{DDEBF7}\textbf{0.04928} & \cellcolor[HTML]{DDEBF7}\textbf{0.00952} & \cellcolor[HTML]{DDEBF7}\textbf{138.32} & \cellcolor[HTML]{DDEBF7}\textbf{0.07571} & \cellcolor[HTML]{DDEBF7}\textbf{0.02063} & \cellcolor[HTML]{DDEBF7}\textbf{106.07} & \cellcolor[HTML]{DDEBF7}\textbf{0.11971} & \cellcolor[HTML]{DDEBF7}\textbf{0.04582} & \cellcolor[HTML]{DDEBF7}\textbf{78.37} & \cellcolor[HTML]{DDEBF7}\textbf{0.19118} & \cellcolor[HTML]{DDEBF7}\textbf{0.09757} & \cellcolor[HTML]{DDEBF7}\textbf{56.40} & \\
\rowcolor[HTML]{EAF4FB}
& DNMS vs Average Baseline & $\uparrow$ 235.12\% & $\uparrow$ 2992.26\% & $\uparrow$ 57.80\% & $\uparrow$ 249.82\% & $\uparrow$ 2341.35\% & $\uparrow$ 61.84\% & $\uparrow$ 269.17\% & $\uparrow$ 1881.29\% & $\uparrow$ 66.19\% & $\uparrow$ 291.71\% & $\uparrow$ 1554.53\% & $\uparrow$ 70.36\% & $\uparrow$ 839.29\% \\

\midrule
\multirow{8}{*}{Amazon-Kindle}
& NCL & 0.01750 & 0.00291 & 98.49 & 0.02844 & 0.00637 & 82.60 & 0.04653 & 0.01296 & 68.88 & 0.07545 & 0.02557 & 57.50 & \\
& SelfCF & 0.01258 & 0.00590 & 73.44 & 0.02108 & 0.01090 & 63.39 & 0.03515 & 0.01934 & 55.24 & 0.05955 & 0.03446 & 47.58 & \\
& LightGCN & 0.00774 & 0.00208 & 103.29 & 0.01301 & 0.00398 & 88.16 & 0.02248 & 0.00783 & 74.70 & 0.03964 & 0.01541 & 63.90 & \\
& SGL & 0.04755 & 0.01676 & 60.18 & 0.07172 & 0.02917 & 52.60 & 0.10669 & 0.04935 & 45.68 & 0.15656 & 0.08280 & 39.55 & \\
& SimGCL & 0.06263 & 0.00752 & 70.21 & 0.09414 & 0.01738 & 59.42 & 0.14004 & 0.03885 & 49.74 & 0.20400 & 0.08075 & 41.40 & \\
& GDMSR & 0.02459 & 0.00275 & 89.93 & 0.03686 & 0.00601 & 77.91 & 0.05482 & 0.01224 & 67.33 & 0.08167 & 0.02406 & 57.92 & \\
& DNMS & \cellcolor[HTML]{DDEBF7}\textbf{0.25740} & \cellcolor[HTML]{DDEBF7}\textbf{0.13473} & \cellcolor[HTML]{DDEBF7}\textbf{35.64} & \cellcolor[HTML]{DDEBF7}\textbf{0.33441} & \cellcolor[HTML]{DDEBF7}\textbf{0.20688} & \cellcolor[HTML]{DDEBF7}\textbf{31.15} & \cellcolor[HTML]{DDEBF7}\textbf{0.42607} & \cellcolor[HTML]{DDEBF7}\textbf{0.30204} & \cellcolor[HTML]{DDEBF7}\textbf{27.28} & \cellcolor[HTML]{DDEBF7}\textbf{0.53167} & \cellcolor[HTML]{DDEBF7}\textbf{0.42272} & \cellcolor[HTML]{DDEBF7}\textbf{23.92} & \\
\rowcolor[HTML]{EAF4FB}
& DNMS vs Average Baseline & $\uparrow$ 794.83\% & $\uparrow$ 2031.58\% & $\uparrow$ 56.85\% & $\uparrow$ 656.45\% & $\uparrow$ 1581.65\% & $\uparrow$ 55.93\% & $\uparrow$ 530.11\% & $\uparrow$ 1189.21\% & $\uparrow$ 54.73\% & $\uparrow$ 417.13\% & $\uparrow$ 864.19\% & $\uparrow$ 53.38\% & $\uparrow$ 690.50\% \\

\midrule
\multirow{8}{*}{Amazon-Book}
& NCL & 0.01323 & 0.00214 & 135.45 & 0.02174 & 0.00405 & 114.54 & 0.03552 & 0.00794 & 95.87 & 0.05808 & 0.01531 & 79.77 & \\
& SelfCF & 0.00978 & 0.00412 & 113.73 & 0.01589 & 0.00726 & 95.66 & 0.02750 & 0.01325 & 81.47 & 0.04648 & 0.02354 & 69.25 & \\
& LightGCN & 0.00812 & 0.00099 & 158.75 & 0.01369 & 0.00217 & 132.32 & 0.02262 & 0.00371 & 113.83 & 0.03937 & 0.00753 & 94.10 & \\
& SGL & 0.05079 & 0.00878 & 86.72 & 0.07905 & 0.01737 & 73.26 & 0.12355 & 0.03530 & 61.55 & 0.18904 & 0.07337 & 51.35 & \\
& SimGCL & 0.05269 & 0.00881 & 85.79 & 0.08191 & 0.01888 & 71.96 & 0.12644 & 0.03780 & 60.63 & 0.19329 & 0.07842 & 50.67 & \\
& GDMSR & 0.03074 & 0.00511 & 135.98 & 0.04833 & 0.01065 & 113.35 & 0.07440 & 0.02057 & 95.83 & 0.11617 & 0.04035 & 79.40 & \\
& DNMS & \cellcolor[HTML]{DDEBF7}\textbf{0.21102} & \cellcolor[HTML]{DDEBF7}\textbf{0.11154} & \cellcolor[HTML]{DDEBF7}\textbf{58.01} & \cellcolor[HTML]{DDEBF7}\textbf{0.31587} & \cellcolor[HTML]{DDEBF7}\textbf{0.20262} & \cellcolor[HTML]{DDEBF7}\textbf{48.84} & \cellcolor[HTML]{DDEBF7}\textbf{0.45360} & \cellcolor[HTML]{DDEBF7}\textbf{0.34371} & \cellcolor[HTML]{DDEBF7}\textbf{41.12} & \cellcolor[HTML]{DDEBF7}\textbf{0.61610} & \cellcolor[HTML]{DDEBF7}\textbf{0.52940} & \cellcolor[HTML]{DDEBF7}\textbf{35.03} & \\
\rowcolor[HTML]{EAF4FB}
& DNMS vs Average Baseline & $\uparrow$ 665.72\% & $\uparrow$ 2134.52\% & $\uparrow$ 51.42\% & $\uparrow$ 627.22\% & $\uparrow$ 1913.45\% & $\uparrow$ 51.25\% & $\uparrow$ 563.76\% & $\uparrow$ 1639.28\% & $\uparrow$ 51.55\% & $\uparrow$ 475.41\% & $\uparrow$ 1231.71\% & $\uparrow$ 50.49\% & $\uparrow$ 787.98\% \\

\multirow{8}{*}{MashupAPI}
& NCL & 0.44304 & 0.38361 & 18.93 & 0.55209 & 0.49050 & 16.02 & 0.68062 & 0.62945 & 13.53 & 0.79942 & 0.76010 & 11.89 & \\
& SelfCF & 0.03505 & 0.01069 & 170.78 & 0.07400 & 0.03563 & 89.12 & 0.14411 & 0.08195 & 51.47 & 0.27945 & 0.19359 & 29.41 & \\
& LightGCN & 0.17722 & 0.14846 & 37.86 & 0.28627 & 0.24466 & 26.11 & 0.48491 & 0.41686 & 17.94 & 0.65336 & 0.58551 & 14.11 & \\
& SGL & 0.52970 & 0.58314 & 7.80 & 0.72055 & \cellcolor[HTML]{DDEBF7}\textbf{0.76485} & 10.09 & 0.89776 & 0.92280 & 9.85 & 0.98734 & \cellcolor[HTML]{DDEBF7}\textbf{0.98931} & \cellcolor[HTML]{DDEBF7}\textbf{9.83} & \\
& SimGCL & 0.31938 & 0.23990 & 25.73 & 0.49075 & 0.41093 & 17.99 & 0.64849 & 0.58076 & 14.23 & 0.77507 & 0.72684 & 12.24 & \\
& GDMSR & 0.09932 & 0.09501 & 42.74 & 0.15579 & 0.14846 & 30.56 & 0.24830 & 0.24109 & 22.87 & 0.40019 & 0.39430 & 16.48 & \\
& DNMS & \cellcolor[HTML]{DDEBF7}\textbf{0.55463} & \cellcolor[HTML]{DDEBF7}\textbf{0.66732} & \cellcolor[HTML]{DDEBF7}\textbf{6.84} & \cellcolor[HTML]{DDEBF7}\textbf{0.74285} & 0.58971 & \cellcolor[HTML]{DDEBF7}\textbf{8.29} & \cellcolor[HTML]{DDEBF7}\textbf{0.90143} & \cellcolor[HTML]{DDEBF7}\textbf{0.92473} & \cellcolor[HTML]{DDEBF7}\textbf{9.82} & \cellcolor[HTML]{DDEBF7}\textbf{0.98849} & 0.98095 & 9.92 & \\
\rowcolor[HTML]{EAF4FB}
& DNMS vs Average Baseline & $\uparrow$ 107.51\% & $\uparrow$ 174.09\% & $\uparrow$ 86.49\% & $\uparrow$ 95.53\% & $\uparrow$ 68.89\% & $\uparrow$ 73.81\% & $\uparrow$ 74.23\% & $\uparrow$ 93.13\% & $\uparrow$ 54.64\% & $\uparrow$ 52.28\% & $\uparrow$ 61.27\% & $\uparrow$ 36.65\% & $\uparrow$ 81.54\% \\

\midrule
\rowcolor[HTML]{FCE4D6}
Overall & Average DNMS improvement & $\uparrow$ 405.46\% & $\uparrow$ 1498.05\% & $\uparrow$ 65.40\% & $\uparrow$ 360.61\% & $\uparrow$ 1202.71\% & $\uparrow$ 63.62\% & $\uparrow$ 370.61\% & $\uparrow$ 1036.83\% & $\uparrow$ 60.56\% & $\uparrow$ 325.73\% & $\uparrow$ 823.44\% & $\uparrow$ 57.18\% & $\uparrow$ 522.52\% \\
\bottomrule
\multicolumn{15}{l}{\footnotesize Cov = coverage, LTC = long-tail coverage, PB = popularity bias.} \\
\end{tabular*}
\end{table*}
\end{landscape}
\FloatBarrier

\subsection{Popularity-bias and long-tail metrics}

DNMS is developed to reduce the popularity-bias and thus it further evaluated the recommendation lists via popularity-bias and long-tail metrics. It measured the mean popularity of those items that were recommended, where lower values demonstrate that there is less concentration on popular items. As shown in table~\ref{tab:coverage_bias}, among all the datasets, the proposed DNMS achieved better results as compared to baseline models. Furthermore, the coverage and long-tail  revealed that the proposed DNMS retrieves a wide set of items, shows more long-tail items  compared to the baseline models. Moreover, the popularity bias is overcome in most of the cases, indicating that the proposed DNMS degree-null motif reduce the relies on high popular items.

\myfig{\textwidth}{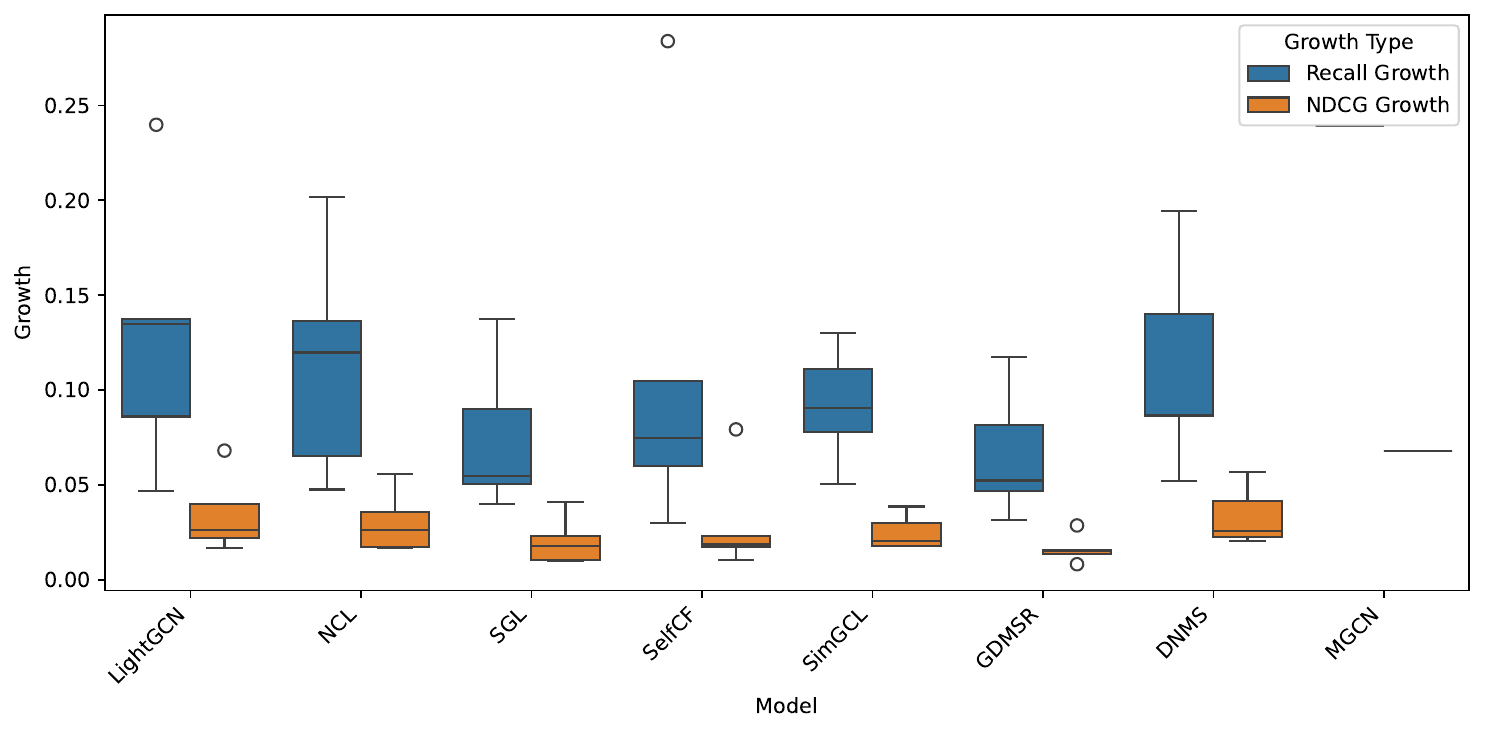}{Recommendation length sensitivity analysis.}{fig:fig3}

Figure~\ref {fig:fig3} demonstrates the growth of Recall and NDCG using $K= 5 to 40$. The results reveal that when the recommendation list expands, the proposed model is consistenttly perform the better results as compared to baseline models.
The plot of Recall shows larger growth, as it is expected, and increases along with larger recommendation lists; on the other hand, the NDCG is sensitive to the relevance of items to the rank. 

\FloatBarrier
Overall, the performance metrics table demonstrates that the DNMS is highly efficient and degree-aware in the use of informative motifs. Unlike treating raw motif frequency directly, the DNMS can filter motif closures before passing to node degree. Thus, using these guidelines, the DNMS keep the meaningful higher-order simplices and reduces the popularity noise.  The DNMS achieved high performance on extremely skewed and popularity-biased datasets such as iFashion and MashupAPI. In the same way, the model DNMS remain strongest on denser datasets such as Douban-Book, Amazon-Book and Amazon-Kindle against the baseline models. These findings demonstrate that the DNMS is helpful and valuable in recommendation scenarios where it is affected by sparsity and popularity noise.\\

\myfig{\textwidth}{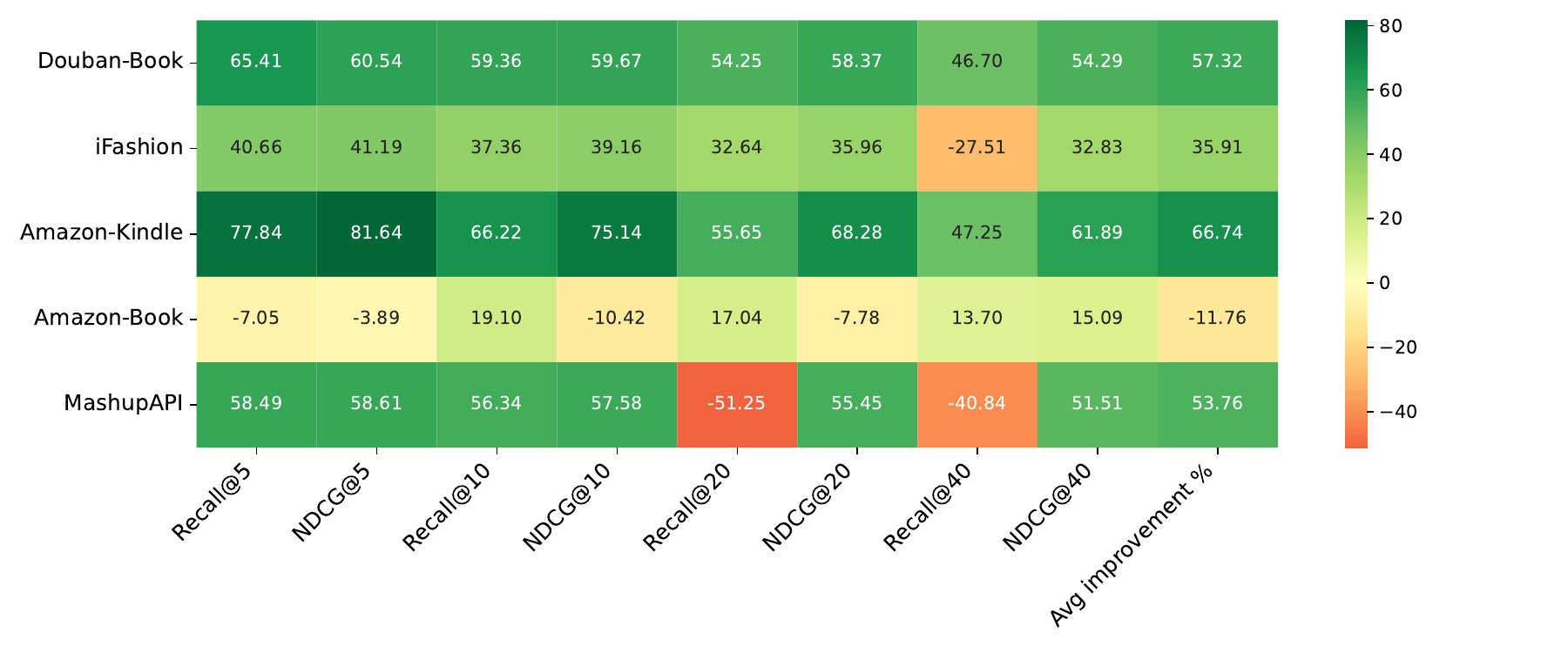}{Heatmap plot.}{fig:fig4}

\myfig{\textwidth}{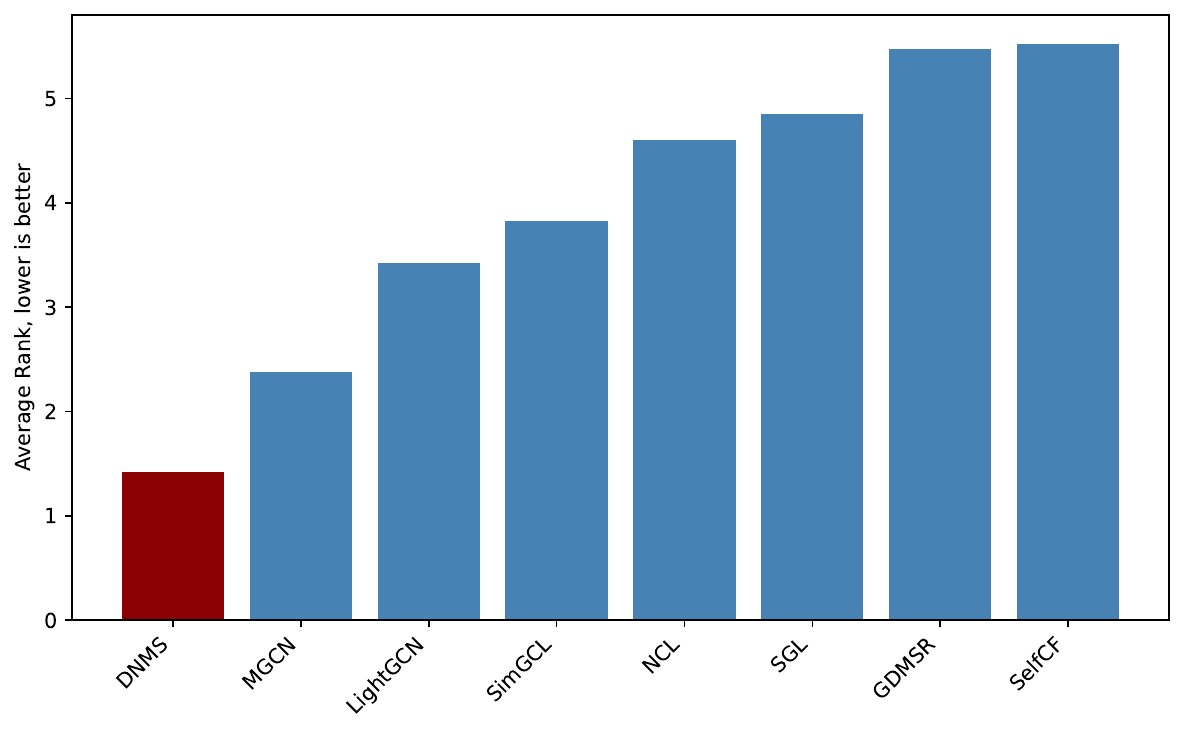}{Average rank.}{fig:fig5}

The heatmap ~\ref{fig:fig4} shows the metric-level proofs of the proposed DNMS enhancement. The large positive values indicate that the proposed method is better than the baseline models.
Furthermore, the DNMS method performs better than the baseline approaches on Douban-Book and Amazon-Kindle datasets, whereas on Amazon-Book, it shows mixed behaviour.\\
In the same way, the average rank plot \ref{fig:fig5}  is constructed for the proposed method against the baseline models. The lower values indicate that the model is better than the other models. The figure reveals that the performance of the DNMS method is by chance, but it shows consistency and stability across various datasets.

\myfig{\textwidth}{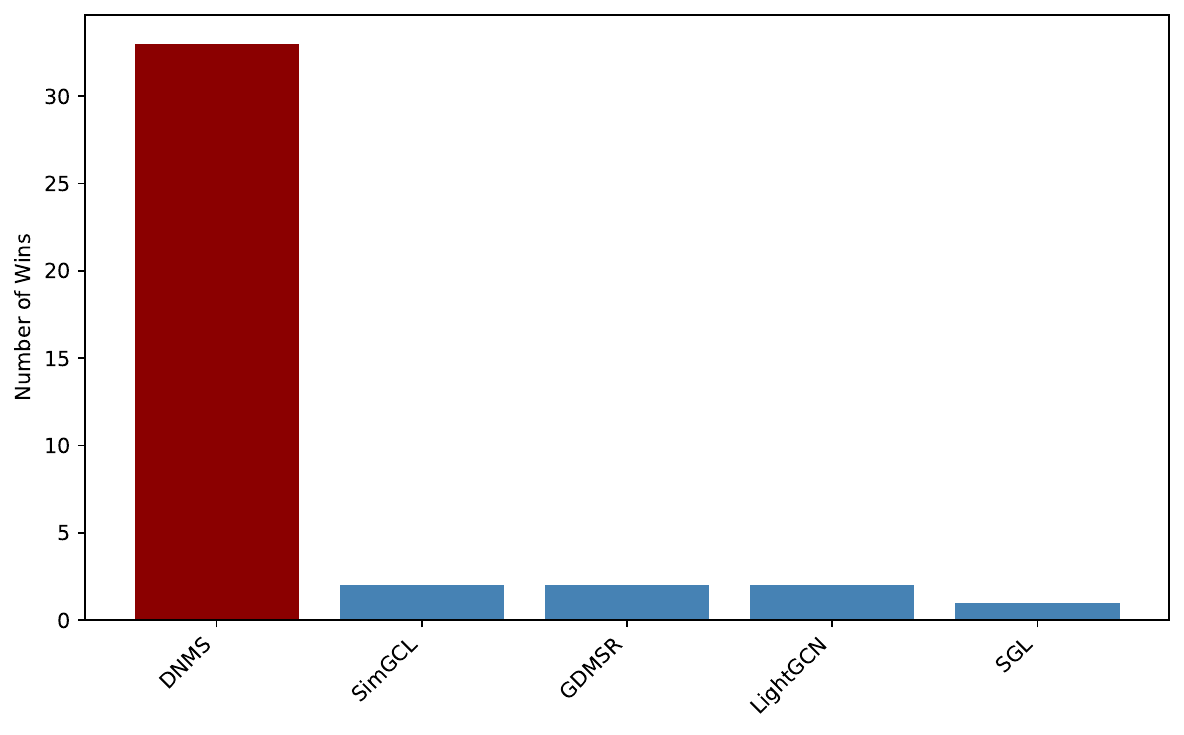}{Win count.}{fig:fig6}

Figure \ref{fig:fig6} display and counts for each models that how many times it achieved the best results using various datasets. In our case, there is a chance of 40 possible wins, as we are using five datasets and eight evaluation metrics. 
Based on this descriptive evaluation, the proposed model achieved the highest rank among the baseline models.

In addition to more detailed descriptive statistics, in the table ~\ref{tab:statistical_comparison} and plots provide a broader evaluation of the proposed DNMS. After Holm correction, the proposed DNMS is better than the other methods. In a stricter comparison, in each dataset-metric cell, the proposed DNMS obtained thirty-three wins with a two-sided Wilcoxon $p$-value of $8.98\times10^{-5}$ and a median relative $2.50\%$ of improvement.\\
In the table ~\ref{tab:friedman_ranks} provides the Friedman ranking scores and critical difference diagram that support the proposed DNMS among the other baseline models. \\
Moreover, the critical difference plot ~\ref {fig:fig7}, the median relative improvement percentage ~\ref {fig:fig8} and the gain-loss heatmap plot ~\ref {fig:fig9} revealed that the proposed DNMS performs better than the other models. 

\FloatBarrier
\myfig{\textwidth}{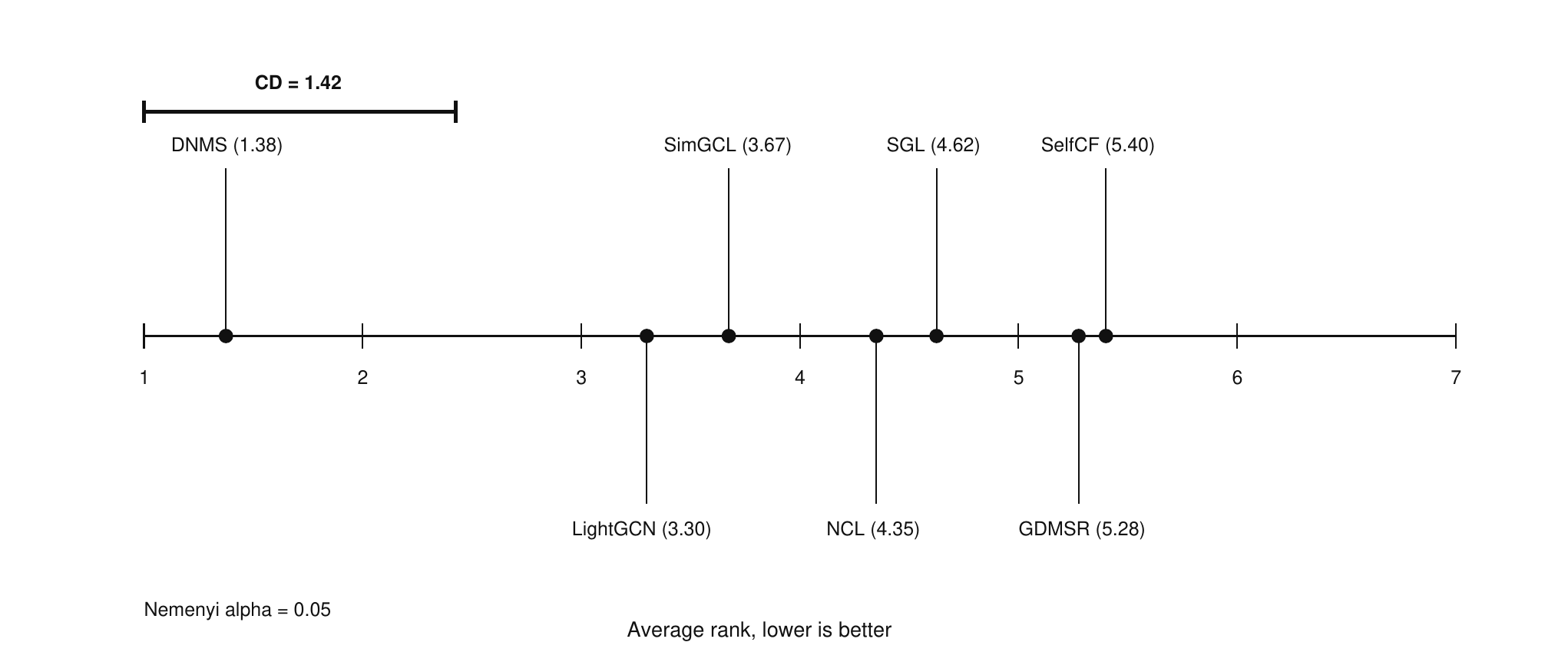}{Critical difference plot.}{fig:fig7}

\myfig{\textwidth}{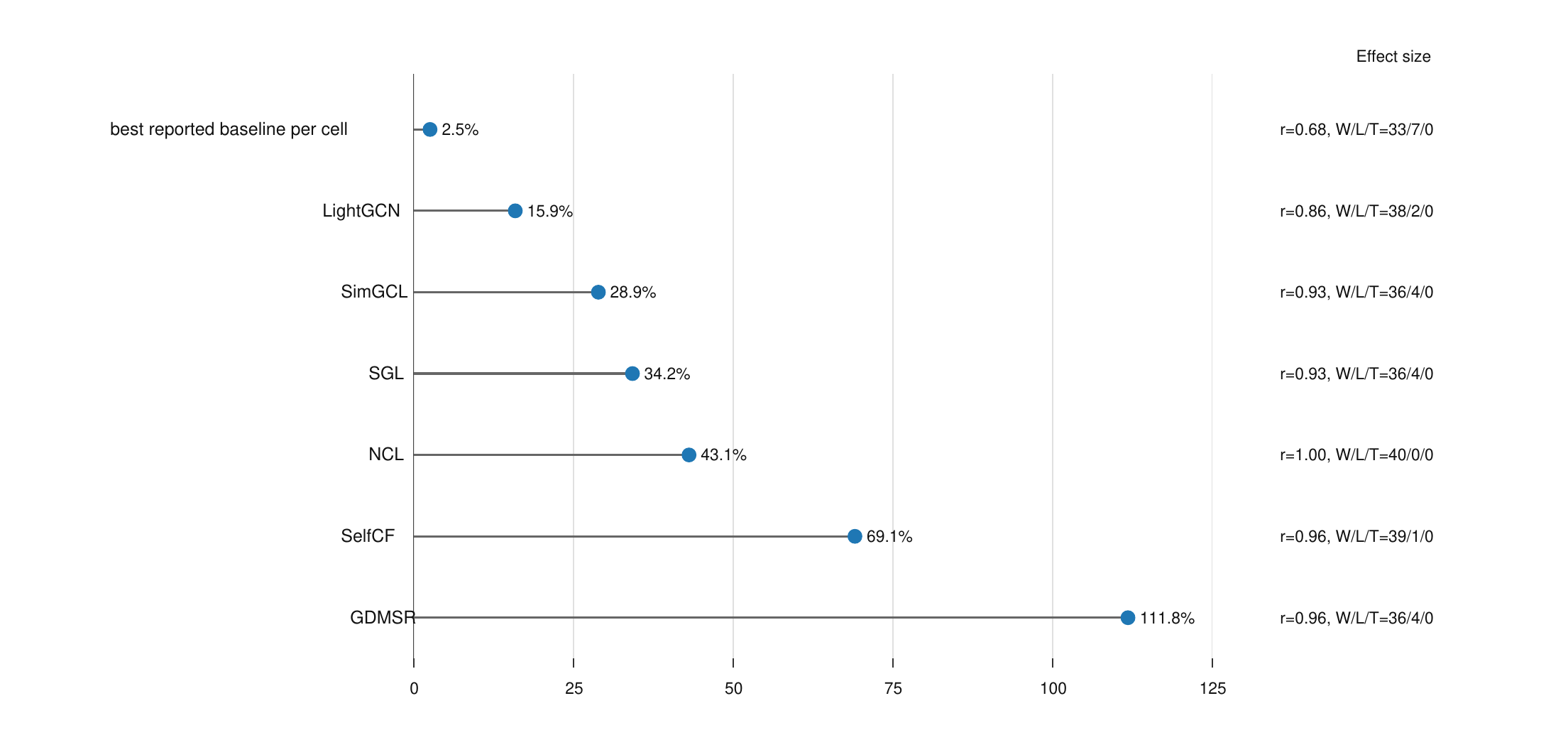}{Median relative improvement percentage.}{fig:fig8}

\myfig{\textwidth}{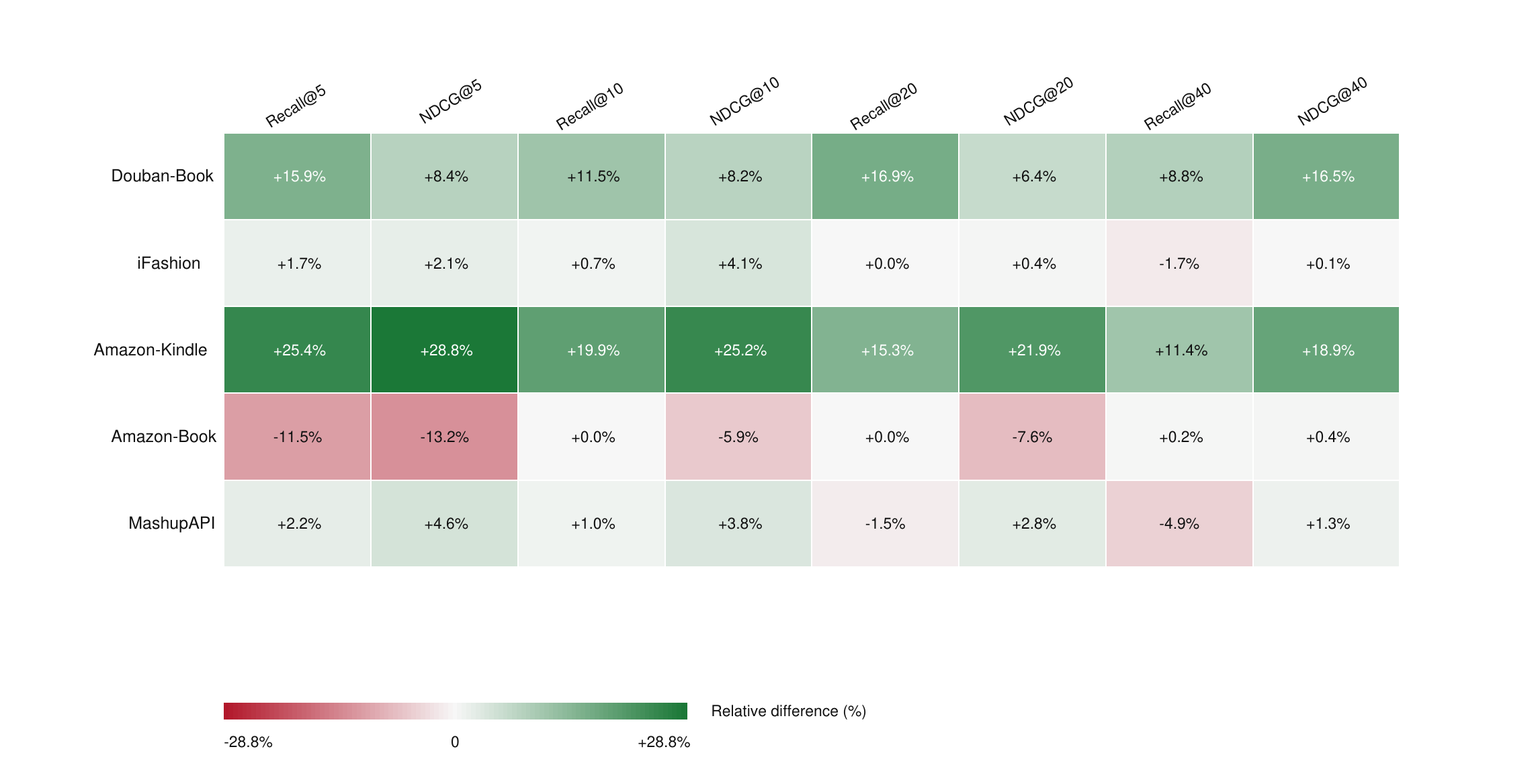}{Gain-loss Heatmap plot.}{fig:fig9}


\FloatBarrier
\begin{table}[!htbp]
\centering
\caption{Comparison of DNMS against baseline models.}
\label{tab:statistical_comparison}
\small
\begin{tabular}{lccccc}
\toprule
Comparison & W--L--T & $W^{+}$ & Holm-adjusted $p$ & Effect size $r$ & Median improvement \\
\midrule
DNMS vs LightGCN       & 38--2--0 & 761.0 & $1.63\times10^{-7}$  & 0.856 & 15.85\% \\
DNMS vs NCL            & 40--0--0 & 820.0 & $1.09\times10^{-11}$ & 1.000 & 43.07\% \\
DNMS vs SGL            & 36--4--0 & 791.0 & $7.79\times10^{-9}$  & 0.929 & 34.21\% \\
DNMS vs SelfCF         & 39--1--0 & 802.0 & $2.30\times10^{-9}$  & 0.956 & 69.06\% \\
DNMS vs SimGCL         & 36--4--0 & 792.0 & $7.79\times10^{-9}$  & 0.932 & 28.87\% \\
DNMS vs GDMSR          & 36--4--0 & 802.0 & $2.30\times10^{-9}$  & 0.956 & 111.82\% \\
DNMS vs best baseline  & 33--7--0 & 687.5 & $8.98\times10^{-5}$* & 0.677 & 2.50\% \\
\bottomrule
\multicolumn{6}{l}{\footnotesize *The best-baseline row reports the two-sided Wilcoxon $p$-value without Holm correction,} \\
\multicolumn{6}{l}{\footnotesize as it is a distinguish stricter comparison not one of the six pairwise baseline tests.} \\
\end{tabular}
\end{table}
\FloatBarrier
\begin{table}[!htbp]
\centering
\caption{Friedman average ranks and Nemenyi critical difference.}
\label{tab:friedman_ranks}
\small
\begin{tabular}{lccccc}
\toprule
Algorithm & Average rank & $N_{\mathrm{blocks}}$ & Friedman $Q$ & Friedman $p$ & Nemenyi CD $(\alpha=0.05)$ \\
\midrule
DNMS     & 1.375 & \multirow{7}{*}{40} & \multirow{7}{*}{99.300} & \multirow{7}{*}{$3.51\times10^{-19}$} & \multirow{7}{*}{1.425} \\
LightGCN & 3.300 &  &  &  &  \\
SimGCL   & 3.675 &  &  &  &  \\
NCL      & 4.350 &  &  &  &  \\
SGL      & 4.625 &  &  &  &  \\
GDMSR    & 5.275 &  &  &  &  \\
SelfCF   & 5.400 &  &  &  &  \\
\bottomrule
\end{tabular}
\end{table}

\begin{table}[t]
\centering\small
\caption{Relative gain (\%) of DNMS over the strongest baseline for each dataset and metric.}
\label{tab:gain-best}
\begin{tabular}{lrrrrrrrrr}
\toprule
Dataset & R@5 & N@5 & R@10 & N@10 & R@20 & N@20 & R@40 & N@40 & Mean \\
\midrule
Douban-Book & +15.9$^{N}$ & +8.4$^{N}$ & +11.5$^{N}$ & +8.2$^{N}$ & +16.9$^{N}$ & +6.4$^{N}$ & +8.8$^{N}$ & +16.5$^{N}$ & +11.6 \\
iFashion & +1.7$^{S}$ & +2.1$^{S}$ & +0.7$^{S}$ & +4.1$^{S}$ & +0.0$^{S}$ & +0.4$^{S}$ & $-$1.7$^{S}$ & +0.1$^{S}$ & +0.9 \\
Amazon-Kindle & +25.4$^{L}$ & +28.8$^{L}$ & +19.9$^{L}$ & +25.2$^{L}$ & +15.3$^{L}$ & +21.9$^{L}$ & +11.4$^{L}$ & +18.9$^{L}$ & +20.8 \\
Amazon-Book & $-$11.5$^{C}$ & $-$13.2$^{G}$ & +0.0$^{C}$ & $-$5.9$^{G}$ & +0.0$^{C}$ & $-$7.6$^{C}$ & +0.2$^{C}$ & +0.4$^{C}$ & $-$4.7 \\
MashupAPI & +2.2$^{L}$ & +4.6$^{M}$ & +1.0$^{L}$ & +3.8$^{M}$ & $-$1.5$^{L}$ & +2.8$^{M}$ & $-$4.9$^{L}$ & +1.3$^{M}$ & +1.2 \\
\midrule Mean & +6.7 & +6.1 & +6.6 & +7.1 & +6.2 & +4.8 & +2.8 & +7.4 & +6.0 \\
\bottomrule
\end{tabular}

\smallskip
\parbox{0.95\linewidth}{\footnotesize Superscripts give the strongest baseline: N = NCL, L = LightGCN, S = SGL, C = SimGCL, G = GDMSR, M = MGCN (MashupAPI only).}
\end{table}

\begin{table}[t]
\centering\small
\caption{Dataset-level gain of DNMS over each baseline.}
\label{tab:dataset-level}
\begin{tabular}{lrrrr}
\toprule
Baseline & Mean gain (\%) & 95\% CI (\%) & Metric W--L & Datasets won \\
\midrule
LightGCN & +14.8 & [+4.6, +26.0] & 38--2 & 5/5 \\
NCL & +36.3 & [+8.6, +71.0] & 40--0 & 5/5 \\
SimGCL & +41.2 & [$-$14.6, +133.4] & 36--4 & 4/5 \\
SelfCF & +83.9 & [+0.6, +236.1] & 39--1 & 5/5 \\
GDMSR & +96.3 & [+15.3, +234.3] & 36--4 & 4/5 \\
SGL & +105.1 & [$-$39.9, +599.3] & 36--4 & 5/5 \\
\midrule Strongest baseline & +5.5 & [$-$6.2, +18.6] & 33--7 & 4/5 \\
\bottomrule
\end{tabular}

\smallskip
\parbox{0.95\linewidth}{\footnotesize Metrics are averaged on the log-ratio scale within each dataset, and the datasets ($n=5$) are the units of analysis. Mean gain is the geometric mean. Intervals are $t$-based and not adjusted for multiple comparisons.}
\end{table}

\begin{table}[t]
\centering\small
\caption{DNMS against its LightGCN backbone at $K=20$.}
\label{tab:backbone}
\begin{tabular}{lrrrrrrrrr}
\toprule
 & \multicolumn{2}{c}{Gain (\%)} & \multicolumn{2}{c}{Cov@20} & \multicolumn{2}{c}{LTC@20} & \multicolumn{3}{c}{PB@20} \\
\cmidrule(lr){2-3}\cmidrule(lr){4-5}\cmidrule(lr){6-7}\cmidrule(lr){8-10}
Dataset & R@20 & N@20 & LightGCN & DNMS & LightGCN & DNMS & LightGCN & DNMS & Change (\%) \\
\midrule
Douban-Book & +19.2 & +29.0 & 0.013 & 0.260 & 0.008 & 0.151 & 203.4 & 55.6 & $-$72.7 \\
iFashion & +8.8 & +12.2 & 0.008 & 0.120 & 0.001 & 0.046 & 268.0 & 78.4 & $-$70.8 \\
Amazon-Kindle & +15.3 & +21.9 & 0.022 & 0.426 & 0.008 & 0.302 & 74.7 & 27.3 & $-$63.5 \\
Amazon-Book & +18.9 & +12.7 & 0.023 & 0.454 & 0.004 & 0.344 & 113.8 & 41.1 & $-$63.9 \\
MashupAPI & $-$1.5 & +3.1 & 0.485 & 0.901 & 0.417 & 0.925 & 17.9 & 9.8 & $-$45.3 \\
\bottomrule
\end{tabular}

\smallskip
\parbox{0.95\linewidth}{\footnotesize Higher is better for Cov and LTC; lower is better for PB. This compares the complete DNMS model with its backbone and does not separate the contribution of individual components.}
\end{table}

\begin{table}[t]
\centering\small
\caption{Sensitivity of the mean gain over the strongest baseline to each dataset.}
\label{tab:loo}
\begin{tabular}{lr}
\toprule
Dataset left out & Mean gain (\%) \\
\midrule
Douban-Book & +4.6 \\
iFashion & +7.2 \\
Amazon-Kindle & +2.2 \\
Amazon-Book & +8.6 \\
MashupAPI & +7.2 \\
\midrule None (all five) & +6.0 \\
\bottomrule
\end{tabular}

\smallskip
\parbox{0.95\linewidth}{\footnotesize Arithmetic mean over datasets and eight metrics.}
\end{table}

\clearpage
\section{Conclusion and Directions for Future Work}
In this study, we developed a new method called degree-null motif surprisal DNMS for graph recommendation. In this study, the proposed method used higher-order structural information by using motif closures under the degree-null probability. 
 In contrast to common graph contrastive learning methods that construct augmented views via random graph modifications, embedding noise, or building views via uniformly edge-drop scheme, DNMS constructs its additional graph view from motif closures that remain significant after correcting for node-degree effects. This design enables the model to preserve meaningful higher-order structural signals while reducing popularity-induced motif noise.

Using comprehensive experiments on five datasets, It reveals that the DNMS provides a more selective and reliable use of motif information for recommendation. The results show that the proposed method is particularly effective on sparse and popularity-skewed datasets, where high-degree items can otherwise dominate motif construction. By retaining only meaningful closures, DNMS improves the quality of the motif-enhanced graph view and supports more robust user-item representation learning.

The proposed method is developed within the graph-based collaborative filtering framework, where degree-calibrated motif closures define refined higher-order neighborhoods for message propagation and contrastive learning. A promising direction for future work is to further analyze the spectral and topological properties of the degree-corrected motif graph, including its effect on graph connectivity, stability, and generalization. In addition, extending DNMS with more expressive graph backbones, adaptive motif selection, and simplicial complex-based higher-order structures may further improve its ability to model complex recommendation scenarios across different domains.

\section*{Acknowledgements}
This research received no specific grant from any funding agency in the public, commercial, or not-for-profit sectors.

\section*{Declaration of generative AI.}
Statement: During the preparation of this work the author(s) used Claude in order to improve readability. After using this tool/service, the author(s) reviewed and edited the content as needed and take(s) full responsibility for the content of the published article.
\FloatBarrier
\clearpage
\bibliographystyle{apalike}
\bibliography{references}

\end{document}